\documentclass[aps,prl,reprint,superscriptaddress,amsmath,amssymb,%
longbibliography]{revtex4-2}
\usepackage{tikz}
\usepackage[T1]{fontenc}
\usepackage{lmodern}
\usepackage{mathrsfs}
\usepackage{microtype}
\usepackage{xcolor}
\definecolor{inkblue}{RGB}{20,70,107}
\definecolor{oxide}{RGB}{147,60,26}
\usepackage[hypertexnames=false,colorlinks=true,linkcolor=inkblue,%
citecolor=inkblue,urlcolor=inkblue]{hyperref}
\usepackage{bookmark}
\newcommand{\LetterTitle}{A Common Probability Completion for Quantum
Correlations, Steering, and Multipartite States}
\newcommand{\DraftAuthors}{%
  \author{Xiang Zhou}%
  \email[Contact author: ]{zhou122@mail.ustc.edu.cn}%
  \affiliation{Independent Researcher, Hefei, China}%
}
\DeclareMathOperator{\Tr}{Tr}

\newcommand{\ket}[1]{\lvert #1\rangle}
\newcommand{\bra}[1]{\langle #1\rvert}
\newcommand{\proj}[1]{\ket{#1}\!\bra{#1}}
\newcommand{\UPCmin}{\operatorname{UPC\text{-}Min}}
\newcommand{\UPCp}[1]{\mathrm{UPC}_{#1}}
\newcommand{\Qcal}{\mathcal Q_{\rm cal}}
\newcommand{\Mupc}{\mathcal M_{\rm UPC}}
\newcommand{\RR}{\mathsf R}
\newcommand{\FF}{\mathsf F}
\newcommand{\UU}{\mathsf U}
\newcommand{\BB}{\mathsf B}
\newcommand{\by}{\boldsymbol y}
\newcommand{\bbout}{\boldsymbol b}
\newcommand{\biidx}{\boldsymbol i}
\newcommand{\bx}{\boldsymbol x}
\newcommand{\baout}{\boldsymbol a}
\newcommand{\Tcal}{\mathcal T_{\BB}}
\newcommand{\Krec}{\mathcal K_{\RR}}
\newcommand{\Mread}{M_{\bbout\mid\by}}
\newcommand{\Pjoint}{P(a,\bbout\mid x,\by)}
\newcommand{\Wread}{W_{\biidx}(\bbout\mid\by)}
\begin{document}
\title{\LetterTitle}
\DraftAuthors
\begin{abstract}
Four families of linear tests on a common probability completion over
real directions characterize quantum correlations, steering
assemblages, and multipartite state statistics. At fixed readouts and
mass bounds, finite dual tests recover normal conditional ensembles.
Varying free readouts and bounds yields the normal spatial
tensor-product model for one or all conditioning parties. For orthogonal
qubit settings, one unbiased and two with equal bias and strength,
a hidden refinement gives the exact steering threshold. One strategy
group vanishes at the transition in the symmetric optimum.
\end{abstract}
\maketitle

Two laboratories record settings and outcomes. Can a quantum source
and local measurements reproduce their correlations? Once Bob
calibrates his apparatus, Alice's outcomes label conditional
preparations on his system. With both apparatuses calibrated, the
laboratories can ask which states of a given pair of systems fit the
data. Can the admissibility of a behavior, a steering assemblage,
and the statistics of a possibly entangled state~\cite{Wiseman,Cavalcanti}
be decided by the same probability constraints?

No-signaling fixes Bob's observed probabilities when Alice's outcome
is forgotten. Distinct mixtures can agree on all his readouts.
An assemblage must sum to the same state even on directions he never
probes. This distinction suggests asking which unobserved probabilities
can consistently complete a table.

Fine-grained uncertainty relations connect local conditional
probabilities to Bell bounds~\cite{Oppenheim2010Uncertainty,ZhouSunYu2024FGUR}.
No disturbance without uncertainty (NDWU) and related
uncertainty--disturbance principles also constrain
nonlocality~\cite{SunZhouYu2019NDWU,Sun2022SelfDuality}.
In the minimal Bell scenario, Yu recovers the quantum set by
convexifying behaviors satisfying a one-sided uncertainty
postulate~\cite{Yu2026Caging}. Sun, Wang, and Yu decompose each quantum
behavior into one from a pure real two-qubit state with real projective
measurements and a local contribution~\cite{SunWangYu2026Exact}.
When one party has two binary measurements and the other has
arbitrary finite settings and outcomes, Ramanathan recovers the
quantum set by convexifying NDWU behaviors with a shared measurement
overlap~\cite{Ramanathan2026NDWU}. We also use his route from conditional
operators with a common marginal to a purification.

Local quantum measurements and no-signaling constrain bipartite
correlations~\cite{Barnum}. With three or more parties, positivity on
products of local tests can admit correlations outside the quantum
set~\cite{Acin}. Composite-system extensions of Gleason's theorem
use local observable algebras, no-disturbance on extensions, and
conditions on local dynamics~\cite{Frembs22,Frembs23}. Operator systems,
channels, and factorizations of multimeters give common descriptions of
correlations and steering~\cite{Marciniak,Hoban,Achenbach2026Multimeters}.

Unified Probability Compatibility (UPC) uses one completion rule
across trust partitions. Each event of a selected party, the
\emph{pivot}, assigns one weight to each real direction of the
remaining system, including nonproduct directions. Finite tests of
these shared weights recover positive trace-class conditional
operators with exact readouts. Requiring one family of free readouts
to work for all pivots admits exactly the same tables as testing
any specified pivot.
Real Hilbert-space geometry, product readouts, and any stated
calibration are explicit inputs. We then ask when a single hidden
ensemble can supply all of Alice's conditional preparations.

\begin{figure}[t]
\centering
\begin{tikzpicture}[x=1cm,y=1cm,font=\sffamily\footnotesize,
  free/.style={draw=inkblue,line width=.9pt,circle,inner sep=0pt,minimum
size=8pt},
  fixed/.style={fill=oxide,rectangle,inner sep=0pt,minimum size=8pt}]
  \node[font=\sffamily\bfseries\small] at (0,0) {Common completion for each
pivot};
  \node at (0,-.4) {One $z_{e,r}$ for (D) and UPC-1 through UPC-4};
  \draw[black!65] (0,-.65)--(0,-.97) (-2.82,-.97)--(2.82,-.97);
  \foreach \i/\word in {-2.82/No calibration,0/Partial calibration,2.82/Full
calibration}{
    \draw[black!65] (\i,-.97)--(\i,-1.16);
    \node at (\i,-1.41) {\word};
  }
  \node[free] at (-3.2,-1.87) {};
  \node[free] at (-2.44,-1.87) {};
  \node[free] at (-.38,-1.87) {};
  \node[fixed] at (.38,-1.87) {};
  \node[fixed] at (2.44,-1.87) {};
  \node[fixed] at (3.2,-1.87) {};
  \draw[oxide,line width=.6pt]
(.13,-2.09)--(.13,-2.19)--(.63,-2.19)--(.63,-2.09)
  (2.19,-2.09)--(2.19,-2.19)--(3.45,-2.19)--(3.45,-2.09);
  \foreach \i/\word/\sym in {-2.82/Correlations/{P(a,b\mid
x,y)},0/Steering/{\{\sigma_{a\mid x}\}},2.82/State statistics/{\Phi_{\mathcal
T}(\rho)}}{
    \node[font=\sffamily\bfseries\footnotesize] at (\i,-2.52) {\word};
    \node at (\i,-2.95) {$\sym$};
  }
\end{tikzpicture}\space{}
\caption{\label{fig:roles}Three calibrations for product tests. Circles
denote free measurements, squares fixed ones. A bracket marks the
fixed block. Each column allows its own realization. Tomographically
complete tests identify the physical assemblage or state.
The TikZ code was AI-assisted.}
\end{figure}
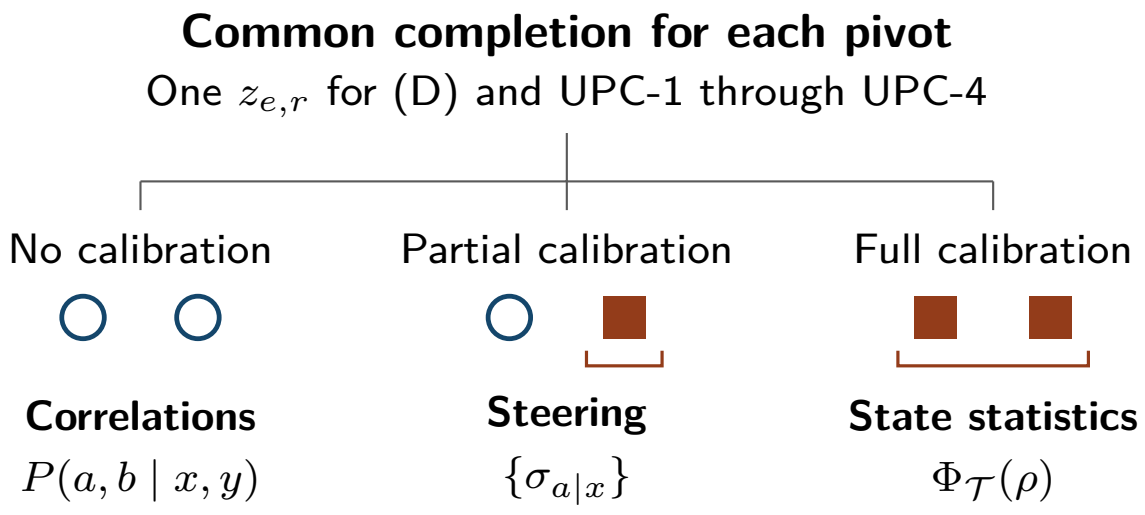

\emph{The probability table and its completion.}
A finite nonempty set $\mathsf C$ of test blocks has nonempty input
sets $X_\ell$ and finite nonempty output sets $A_{\ell,x}$.
The behavior $P(\baout\mid\bx)$ is nonnegative and normalized for each
input tuple. Every subset marginal depends only on inputs in that subset.
Fix $j\in\mathsf C$ with $\RR=\mathsf C\setminus\{j\}\ne\varnothing$
and a reference input $x^0\in X_j$. For $e=(a\mid x)$ write
$q_e=\sum_{\bbout}\Pjoint$, independent of the receiving inputs $\by$.

A real readout framework $\Theta=(\Theta_\ell)_{\ell\in\RR}$ assigns
to each block a space $\mathcal K_\ell=\ell^2(J_\ell,\mathbb R)$ of
dimension $D_\ell\in\{2,3,\ldots\}\cup\{\aleph_0\}$. Each input specifies
an ordered complete orthonormal basis $(u_{\ell,y_\ell,i_\ell})$
and a stochastic kernel $w_{\ell,y_\ell}(b_\ell\mid i_\ell)$ from basis
slots to outcomes. On the completed real tensor product $\Krec$,
of dimension $D_{\RR}$, write
\begin{equation}
 u_{\by,\biidx}=\bigotimes_{\ell\in\RR}u_{\ell,y_\ell,i_\ell},
\quad \Wread=\prod_{\ell\in\RR}w_{\ell,y_\ell}(b_\ell\mid i_\ell).
\label{eq:weights}
\end{equation}
At fixed $\by$ the first $L$ multi-indices in the prescribed enumeration
form $F_L(\by)$, common to all events and outputs. Here $L\in J_{\RR}$
runs from 1 through $D_{\RR}$, or over all positive integers in infinite
dimension. A separate reference basis $(u_i^*)$ defines the projection
$Q_L$ onto its first $L$ vectors, truncated at the dimension.

The direction catalogue $\Omega$ contains every unoriented unit direction
$[u]=\{u,-u\}$ of $\widehat{\Krec}$, including infinite-support vectors.
We use $V=I$ and $\widehat{\Krec}=\Krec$ except when $D_{\RR}=2$.
Then $V$ embeds the original plane in $\mathbb R^3$, so that a real
frame-function theorem applies. Readouts and reference tests stay in
the plane. Put $r_{\by,\biidx}=[Vu_{\by,\biidx}]$. Let
$\mathcal T_{\RR}$ consist of $[Vu_i^*]$ and
$[V(u_i^*+u_h^*)/\sqrt2]$ for $i<h$.

Fix $N\in\mathcal N$, the set of nondecreasing positive integer
sequences $N_k\to\infty$. On the coordinate domain
\begin{equation}
 0\le z_{e,r}\le q_e\qquad(e\in\mathcal E_j,\ r\in\Omega)
 \tag{D}\label{eq:domain}
\end{equation}
with $\mathcal E_j$ the set of pivot events, impose the following rows.
For every event, orthonormal pair $u,v$ in the catalogue space, and
real angle $\theta$, rotate the pair in its plane to $u_\theta,v_\theta$.
The pair carries the same total weight in either basis,
\begin{equation}
 z_{e,[u]}+z_{e,[v]}=z_{e,[u_\theta]}+z_{e,[v_\theta]} .
 \tag{UPC-1}
\end{equation}
For every $k\ge1$, require the unconditional reference mass to satisfy
\begin{equation}
 \sum_a\sum_{i\in J_{\RR},\,i\le N_k}z_{a\mid x^0,[Vu_i^*]}
 \ge 1-2^{-k}.
 \tag{UPC-2}
\end{equation}
Every finite prefix contributes at most the observed probability
for each $e,\by,\bbout$,
\begin{equation}
 \sum_{\biidx\in F_L(\by)}\Wread\,z_{e,r_{\by,\biidx}}
 \le \Pjoint .
 \tag{UPC-3}
\end{equation}
Finally, for every $x$ and $r\in\mathcal T_{\RR}$, require a common sum,
\begin{equation}
 \sum_{a\in A_{j,x}}z_{a\mid x,r}
 =\sum_{a\in A_{j,x^0}}z_{a\mid x^0,r}.
 \tag{UPC-4}
\end{equation}
A zero-probability event has only zero coordinates. None of the tests
divides by $q_e$.

To see what UPC-4 tests, label four orthogonal slots $00,01,10,11$.
Bob reads either the first bit or the second. Alice has two equally
likely outcomes $a=0,1$ at each input $x=0,1$. Assign event $(a\mid x)$
weight $1/2$ in slot $(a,a\oplus x)$, extended to each direction by
multiplying by its squared overlap with that slot. After summing over
$a$, each bit is uniform for either $x$. But the weight on $00$ changes
from $1/2$ to zero. The two readouts miss a change that UPC-4 detects.

For a finite family $\mathscr I$ of rows, merge repeated coordinates,
add their upper bounds, reverse lower inequalities, and add independent
nonnegative slacks. This gives
$A_{\mathscr I}\boldsymbol v=b_{\mathscr I}(P)$ with $\boldsymbol v\ge0$.
Write $m_{\mathscr I}$ for the row count including upper bounds.
We define $\UPCmin(P;\Theta,N,j)$ by requiring, for every such family
and every unrestricted $\lambda\in\mathbb R^{m_{\mathscr I}}$,
\begin{equation}
 A_{\mathscr I}^{\mathsf T}\lambda\ge0
 \ \Longrightarrow\ \lambda^{\mathsf T}b_{\mathscr I}(P)\ge0 .
 \label{eq:dual}
\end{equation}
Farkas' lemma gives feasibility of each finite family. Each row defines
a closed set in the compact product $\prod_{e,r}[0,q_e]$ because it
uses only finitely many coordinates. The finite intersection property
then gives a \emph{global common completion} satisfying all four families
at once~\cite{Bertsimas,Munkres}. Restriction gives the converse.
This argument needs no consistency assumption on separately obtained
finite solutions.

\emph{Exact conditional statistics.}
On $\mathcal H_{\RR}^{\rm aux}=(\Krec)_{\mathbb C}$ the readout is
the product effect
\begin{equation}
 \Mread=\sum_{\biidx}\Wread\proj{u_{\by,\biidx}},
 \label{eq:read}
\end{equation}
where the sum converges strongly. Its local factors are positive
operator-valued measures (POVMs) diagonal in the specified bases.

\emph{Theorem 1.} For fixed $P,j,\Theta$, catalogue data, and any
prescribed $N\in\mathcal N$, $\UPCmin(P;\Theta,N,j)$ holds if and only
if a compatible normal conditional ensemble exists with the following
mass bounds. The ensemble consists of positive trace-class
$\omega_e$ on $\mathcal H_{\RR}^{\rm aux}$ commuting with the
specified conjugation. For all legal labels it satisfies
\begin{align}
 \Tr\omega_e&=q_e,\qquad
 \sum_a\omega_{a\mid x}=\rho_{\RR},\quad \Tr\rho_{\RR}=1,
 \label{eq:sum}\\
 \Tr(\omega_e\Mread)&=\Pjoint,
 \label{eq:exact}\\
 \Tr(Q_{N_k}\rho_{\RR})&\ge1-2^{-k}\qquad(k\ge1).
 \label{eq:mass}
\end{align}
With $\exists N\in\mathcal N$ outside UPC-Min, only
Eqs.~\eqref{eq:sum} and \eqref{eq:exact} are required.

To see how exact probabilities emerge, start with the common completion.
Plane rotations preserve the sum on any orthonormal basis of a finite
subspace. In dimension at least three, the real Gleason
theorem~\cite{Gleason} makes each event's assignment a positive
quadratic form there. Polarization agrees on overlaps. The bound
in~\eqref{eq:domain} and Riesz representation give a bounded positive
operator $S_e$ on the whole catalogue space. Compress to
$\omega_e=V^*S_eV$. For a complete readout basis $(h_s)$ in its prescribed
order, summing UPC-3 over outputs gives
\begin{equation}
 \sum_{s\le L}\|\omega_e^{1/2}h_s\|^2\le q_e .
 \label{eq:hs}
\end{equation}
Thus $\omega_e^{1/2}$ is Hilbert--Schmidt and $\Tr\omega_e\le q_e$.
UPC-4 makes every matrix element of the real sum in
Eq.~\eqref{eq:sum} independent of $x$. UPC-2 forces that sum to have trace
at least one. Since the event bounds add to one, each trace equals
$q_e$. Taking the normal limit of UPC-3 yields an upper bound on each
full readout. Their sum is now $q_e$, so each bound is attained.

Conversely, set
$z_{e,[u]}=\Tr(\omega_e V^*\proj{u}V)$.
Plane projection sums are rotation invariant and all readout terms
are nonnegative. Equations~\eqref{eq:sum}--\eqref{eq:mass} give the
other rows. If $N$ is free, normality gives suitable prefixes since
$Q_L\uparrow I$ (Supplemental Material~\cite{Note1},
Secs.~S1 and S2).

Why fix $N$ first? On a fully calibrated $\ell^2$ system, assign
zero probability to every basis projection. Any finite list admits a
basis state outside the list. Yet no normal state has both zero
diagonal and unit trace. Choosing $N$ anew for each finite test
would miss this inconsistency (Supplemental Material, Sec.~S4).

\emph{Calibration and the choice of pivot.}
Partition the finite nonempty physical party set as
$\mathsf S=\UU\sqcup\BB$. Free parties have finite nonempty input sets.
A nonempty fixed calibration block $\BB$ counts as one test block,
with finitely or countably many inputs and specified projection-valued
measures (PVMs) $\Tcal=(T_{b\mid v})$ on
$\mathcal H_{\BB}=\bigotimes_{\ell\in\BB}\mathcal H_\ell$.
Its tests may be joint or product tests. All output sets remain
finite and nonempty. Without calibration at least two free parties
are required.

For $\tau=\mathrm{fin}$ all physical spaces are nonzero finite-dimensional
complex spaces. For $\tau=\mathrm{normal}$ separable infinite-dimensional
spaces are also allowed. Auxiliary dimensions start at two in the
corresponding class. The set $\Qcal^\tau(\UU,\BB;\Tcal)$ comprises
tables realized by one positive trace-class state $\rho$ of trace one
on the spatial tensor product and free local POVMs, with
\begin{equation}
 P(\baout,b\mid\bx,v)=
 \Tr\!\left[\rho\left(\bigotimes_{\ell\in\UU}E^{(\ell)}_{a_\ell\mid x_\ell}
                 \otimes T_{b\mid v}\right)\right].
 \label{eq:phys}
\end{equation}
Absent factors and labels are omitted.

Before $P$ is given, fix the physical spaces and bases of $\BB$, its
PVMs, and the real framework $\Theta_{\BB}^{\rm cal}$ obtained with
one shared coordinate identification for all its inputs. Prescribe
enumeration rules for each possible dimension tuple. Fix reference
data for each selected framework before any finite test.
Write $\UPCp{j}$ for UPC-Min using all receivers
$\RR(j)$, namely the free parties $\FF=\UU\setminus\{j\}$ and the
fixed block when present. When $\UU\ne\varnothing$, fix $j\in\UU$
for the single-pivot condition. The two membership conditions on $P$ are
\begin{align}
 \Mupc^{\tau,j}\!:\ &\exists(\Theta_\ell)_{\ell\in\FF}\ \exists N\in\mathcal N
 \quad\UPCp{j}(P;\Theta_{\RR(j)},N),\label{eq:single}\\
 \Mupc^\tau\!:\ &\exists(\Theta_\ell)_{\ell\in\UU}\ \exists N\in\mathcal N
 \quad\forall j\in\UU\nonumber\\[-2pt]
 &\hspace{55pt}\UPCp{j}(P;\Theta_{\RR(j)},N).
 \label{eq:all}
\end{align}
In Eq.~\eqref{eq:all} only the pivot is removed from the common free
family. Each pivot may have its own completion $z^{(j)}$.
For $\UU=\varnothing$, both conditions mean
$\exists N\in\mathcal N\,\UPCp{j_*}(\widehat P;\Theta_{\BB}^{\rm cal},N)$,
where $\widehat P(a_*,b\mid x_*,v)=P(b\mid v)$. The formal pivot
$j_*$ has a single event and adds no physical party.

\emph{Theorem 2.} For each fixed interface, either dimension class,
and every allowed pivot $j$ (including $j_*$ in full calibration),
\begin{equation}
 \boxed{\Mupc^{\tau,j}=\Mupc^\tau
 =\Qcal^\tau(\UU,\BB;\Tcal).}
 \label{eq:cal}
\end{equation}

To obtain a physical realization from one pivot, take the ensemble
of Theorem~1. With
calibration, transport its fixed-block coordinates to
$\mathcal H_{\BB}\otimes\mathbb C^2$ and denote the transported
operators by $X_e$. The prescribed tests there are
$\mathcal R(T)=T\otimes P_++\overline T\otimes P_-$, where $P_\pm$
project onto $(\ket0\pm i\ket1)/\sqrt2$ and $J_+$ appends the plus
vector. Set
\begin{equation}
 \sigma_e=2(I_{\FF}\otimes J_+^*)X_e(I_{\FF}\otimes J_+).
 \label{eq:decoder}
\end{equation}
The two sign compressions are conjugates for real self-adjoint
trace-class $X_e$. Thus decoding preserves positivity, trace, the
common sum by linearity, and the probabilities paired with real
external effects. Without calibration take $\sigma_e=\omega_e$.
For a physical pivot, normal GHJW reconstruction~\cite{HJW,Douglas}
realizes these operators by POVMs on one purification of their sum.
For the formal pivot the sole decoded operator is the state.

The converse explains why testing one pivot suffices. Start from
\emph{one} realization of Eq.~\eqref{eq:phys}. Use shared-sign
realification~\cite{McKague}, with one sign space per
free party and one for the entire fixed block. A common-embedding
Naimark dilation~\cite{Paulsen,Blueprint} for each free party supplies
one framework for all its inputs. Conditioning the resulting real
state on each pivot in turn gives separate ensembles. Choose suitable
mass sequences $N^{(j)}$ for these ensembles and take
$N_k=\max_j N^{(j)}_k$ over the finite nonempty pivot set.
The reverse construction of Theorem~1 gives all completions with
this $N$. Restriction to any pivot closes the proof. Passing through
the physical realization allows new free frameworks and avoids
assuming that arbitrary single-pivot witnesses fit together
(Supplemental Material, Sec.~S3).

\emph{What calibration changes.}
Figure~\ref{fig:roles} shows the same question at three levels.
For $\BB=\varnothing$, Eq.~\eqref{eq:phys} gives exactly the multiparty
quantum behaviors $P(\baout\mid\bx)$ in the chosen class. Although only
product readouts are observed, the completed conditional forms are
positive even on nonproduct directions. Thus testing positivity only
on products would lose part of the argument.

With Alice as the only free party and Bob's block trusted, the same
completion gives a steering assemblage $\{\sigma_{a\mid x}\}_{a,x}$,
\begin{align}
 P(a,b\mid x,v)&=\Tr(\sigma_{a\mid x}T_{b\mid v}),\nonumber\\
 \Tr\sigma_{a\mid x}&=q_{a\mid x},\qquad
 \sum_a\sigma_{a\mid x}=\rho_{\BB}.
 \label{eq:steer}
\end{align}
The last equality is the assemblage no-signaling condition.
The conditional state is $\sigma_{a\mid x}/q_{a\mid x}$ when $q_{a\mid x}>0$,
and the subnormalized operator vanishes otherwise.
Rossi \emph{et al.}~\cite{Rossi} study assemblages through tomographically
complete trusted measurements. Such tests identify the assemblage
event by event. Theorem~2 also covers incomplete tests, asking whether
\emph{some} assemblage fits. This addresses quantum admissibility, leaving
steerability a separate question. With additional free receivers the
decoded ensemble lives on their factors together with $\mathcal H_{\BB}$,
and their measurements remain local.

Under full calibration the common-sum test becomes an identity.
The admissible tables are exactly the image of \emph{all} normal
states under $\Phi_{\mathcal T}(\rho)=(\Tr\rho T_{b\mid v})_{b,v}$.
For example, products of local binary tests of basis directions
and their real and imaginary pairwise superpositions identify the
physical multipartite state. This places quantum entanglement on
the original physical tensor factors even when only local instruments
are used. Giving separate, unrestricted auxiliary signs to two trusted
qubits could instead reproduce the statistics of a partial transpose
with eigenvalue $-1/2$ (Supplemental Material, Sec.~S5).
Separability tests in probability representations~\cite{Manko},
entanglement detection with coarse
calibration~\cite{SunSongYu2026CoarseCalibration},
and quantitative bounds from Bell data and
witnesses~\cite{Sun2026LowerBounding,Sun2024Witness} address further
questions. UPC membership includes both separable and entangled states.

\emph{An exact steering boundary.}
Return to Eq.~\eqref{eq:steer}. Bob measures the three Pauli axes
$j=x,y,z$ on a qubit. Alice has three binary settings $i$ with the
same labels. For $a,c=\pm1$ take
\begin{equation}
 P(a,c\mid i,j)=\tfrac14(1+a b_i+ac\,t_i\delta_{ij}),
 \label{eq:pattern}
\end{equation}
where $(b_x,b_y,b_z)=(b,0,b)$ and $(t_x,t_y,t_z)=(q,\eta,q)$.
Assume $b,q,\eta\ge0$, $b+q\le1$, and $\eta\le1$. These data
identify a quantum assemblage with Bob's marginal $I/2$.
Unsteerability requires an additional refinement of the completion.
One hidden ensemble must assign weights and calibrated readouts to
the eight possible triples of Alice's answers. Equivalently the
three POVMs $2\sigma_{a\mid i}$ must have a joint
measurement~\cite{Uola2015Mapping}.

Put $Q=q/\sqrt2$. The $x,z$ pair is compatible precisely for
$b^2+2Q\le1$~\cite{Yu2010Joint}. Subject to this condition, the
triple is unsteerable exactly for $\eta\le\mathcal T(b,q)$.
For $b,q>0$, $b+q<1$, and $b^2+2Q<1$, define $h(w)=\sqrt{1-w^2}$ and
$L(w)=Q[1+h(w)]+bw$. There is a unique $w_*\in(0,1)$ with
\begin{equation}
 \ell=L(w_*)=\frac{w_*}{b+Qw_*},\qquad h_*=h(w_*).
 \label{eq:optw}
\end{equation}
The threshold has two branches,
\begin{equation}
 \mathcal T(b,q)=
 \begin{cases}
 \sqrt{1-\ell^2}/h_*,& w_*\le\ell h_*,\\
 A+B,& w_*>\ell h_* ,
 \end{cases}
 \label{eq:threshold}
\end{equation}
where the second branch uses $A=\sqrt{b^2-Q^2}$ and
$B=\sqrt{(1-b)^2-q^2}$. For $q=0$ the threshold is one.
For $q>0$ its values on $b=0$,
$b^2+2Q=1$, and $b+q=1$ are respectively
$\sqrt{1-2q^2}$, zero, and $A$.

To see why the branch changes, group the strategies by their $x,z$
answers $s,u$. For mass $p_{su}$ and planar Bloch vector
$\boldsymbol r_{su}$ weighted by that mass, positivity leaves at most
$\sqrt{p_{su}^2-\|\boldsymbol r_{su}\|^2}$ for the $y$ correlation.
Splitting each group equally between opposite $y$ answers and
opposite transverse components attains all four bounds at once.
Maximizing their sum after symmetrization leaves two variables,
the mass and the $(X+Z)/\sqrt2$ readout of the $--$ group.
For the interior parameters of Eq.~\eqref{eq:optw}, the symmetric optimum uses
all four groups exactly when $w_*<\ell h_*$. At equality the
$--$ mass vanishes and stays zero throughout the second branch.
The marginals then fix the other three groups, whose capacities
sum to $A+B$.

An invertible filter on Bob's qubit along the same axis~\cite{Ku2022Filters}
gives the necessary conditions
\begin{equation}
 h(w)^2\eta^2+L(w)^2\le1\qquad(0\le w<1).
 \label{eq:filterfamily}
\end{equation}
In the interior, the strongest bound occurs at $w_*$ and is tight
on the first branch.
Continuing its saturating construction past the transition would
require a negative weight.

For $(b,q,\eta)=(3/5,39/100,5/8)$ every pair is compatible, yet
$\mathcal T=\sqrt{5679/20000}+\sqrt{79}/100<0.622$.
This gives a Specker configuration~\cite{Yadavalli2024Qualitative}. The
assemblage is
steerable but satisfies
Eq.~\eqref{eq:filterfamily} for \emph{every} $w$ (the best upper
bound is $0.63060\ldots$). The geometric bound
$2q^2+\eta^2\le1$, exact without bias~\cite{YuOh2013Triple},
also misses this example~\cite{Grinko2025Compatibility}.
Supplemental Material, Sec.~S6, proves the boundary, illustrates
the gap, and compares direct coherence tests~\cite{Kiukas2022Coherence}.

\emph{Relation to physical principles.}
Cabello's reconstruction from simple assumptions uses the existence
and independent composition of Kochen--Specker experiments~\cite{Cabello19}.
The plenitude of ideal correlations (PIC) principle~\cite{PIC} asks
that correlations possible in theories admitting ideal measurements
of all observables be physically realizable. Ideality entails
repeatability and no disturbance of compatible observables.
The Bell result in Sec.~III of Ref.~\cite{PIC} concerns the
commuting-operator set~\cite{NPA}. UPC tests a single table at a given
calibration and requires an exact normal spatial realization.

These distinctions matter even for finite Bell data. Exact
realizations can require infinite dimension~\cite{Coladangelo}, spatial
correlations need not form a closed set~\cite{Slofstra}, and commuting
models can go beyond the closure of finite-dimensional
correlations~\cite{Ji}. Compactness entered only after fixing a
framework and $N$. It gives neither a closure operation nor a finite
decision procedure. The shared signs need not preserve source
independence, a distinction that matters for real formulations
with different composition rules~\cite{Renou,Weilenmann,BarriosHita2026Real}.
Independent qubit devices without shared mixing impose further
restrictions~\cite{Sun2026IndependentQubits}.

Thus one probability completion describes each trust partition.
In Eq.~\eqref{eq:pattern} quantum admissibility holds throughout the
physical domain, whereas the loss of a common hidden refinement
marks the onset of steering. Deriving the direction geometry and
product structure from more elementary assumptions remains open.

\section*{Conflicts of Interest}
The author declares no conflicts of interest.

\section*{AI Use Disclosure}
The author developed the framework, specified the assumptions and
proof objectives, and used ChatGPT (GPT-6.2-Astra and GPT-6.3 Astra)
to explore proof strategies and intermediate derivations.
GPT-6.3 Astra assisted with drafting the Letter and Supplemental Material.
At the author's direction, OpenAI Codex assisted with mathematical
checks, proof revisions, numerical cross-checks, literature comparisons,
and the TikZ code for Figs.~\ref{fig:roles} and S1. The recorded desktop
application version was 26.1209.5187.0. The 2026-12-17 audit session
reported OpenAI Codex with model label GPT-6.3 Astra. Exact model
builds for the Codex sessions were not recorded in the manuscript history.
OpenAI Codex also assisted with the final editorial-fit, compliance,
and independent build audits.
The author reviewed the draft and checked its arguments against
the stated assumptions.
The author takes full responsibility for the manuscript.

\end{document}


\title{Supplemental Material for \textquotedblleft\LetterTitle\textquotedblright}
\DraftAuthors
\maketitle

We give self-contained proofs of the two representation theorems in the Letter.
In Unified Probability Compatibility (UPC), the auxiliary real coordinates are
shared by all tests for a given pivot. Sections~\ref{sec:data} and
\ref{sec:fixed} fix the readout framework and prove Theorem~1.
Section~\ref{sec:cal} specifies which frameworks may vary and proves Theorem~2.
Sections~\ref{sec:limits} and \ref{sec:tomography} examine the role of the
mass sequence and the identification of physical states. Lemma~7 constructs
a completion and is used before the calibration lemmas.
Section~\ref{sec:steering} applies the calibrated representation to a
common hidden refinement and proves the three-setting steering boundary.

\textit{Proof development.}
The author used ChatGPT to explore proof strategies and intermediate
derivations and OpenAI Codex to check and revise arguments. Numerical
cross-checks assisted verification only. The proofs below are analytic.
The Letter's AI Use Disclosure gives tool details and describes the
author's review.

\section{Probability tables and the four tests}\label{sec:data}

\subsection{Probability space and pivot}

Let $\mathsf C$ be a nonempty finite set of labeled test blocks. Block $\ell$
has a nonempty input set $X_\ell$ and a nonempty finite output set
$A_{\ell,x}$ for each $x\in X_\ell$. The inputs may be arbitrary sets in
Theorem~1. For every input tuple $\boldsymbol x$, the behavior
$P(\boldsymbol a\mid\boldsymbol x)$ is a nonnegative distribution of total
mass one on $\prod_{\ell\in\mathsf C}A_{\ell,x_\ell}$. We require
no-signaling for every $\mathsf L\subseteq\mathsf C$. Summing over the
outputs outside $\mathsf L$ gives the same marginal for any two inputs
agreeing on $\mathsf L$. The empty marginal is one. A joint calibrated
test counts as a single block.

Choose a pivot $j\in\mathsf C$ with nonempty receiving set
$\mathsf R=\mathsf C\setminus\{j\}$, and choose $x^0\in X_j$.
Write $\boldsymbol y,\boldsymbol b$ for the receiving inputs and outputs.
An event $e=(a\mid x)$ belongs to
$\mathcal E_j=\{(a\mid x):x\in X_j,\ a\in A_{j,x}\}$. Its probability
\begin{equation}
q_e=P(a\mid x)=\sum_{\boldsymbol b}P(a,\boldsymbol b\mid x,\boldsymbol y),
\qquad \sum_{a\in A_{j,x}}q_{a\mid x}=1
\label{eq:sm-marginal}
\end{equation}
is independent of $\boldsymbol y$. If $q_e=0$, every summand vanishes.
An input with a single output has $q_e=1$. Under full calibration a
formal pivot $j_*$ has a single input $x_*=x^0$ and output $a_*$.
It extends the table by $\widehat P(a_*,b\mid x_*,v)=P(b\mid v)$
without adding a physical party.

\subsection{Real readout framework}

For each $\ell\in\mathsf R$ let $D_\ell\in\{2,3,\ldots\}\cup\{\aleph_0\}$.
The index set $J_\ell$ runs from $1$ to $D_\ell$ in finite dimension
and over all positive integers otherwise. On
$\mathcal K_\ell=\ell^2(J_\ell,\mathbb R)$, each input $y_\ell$ specifies
an ordered complete orthonormal basis
$B_{\ell,y_\ell}=(u_{\ell,y_\ell,i_\ell})_{i_\ell\in J_\ell}$ and a
stochastic kernel from basis indices to outcomes,
\begin{equation}
w_{\ell,y_\ell}(b_\ell\mid i_\ell)\ge0,\qquad
\sum_{b_\ell\in A_{\ell,y_\ell}}w_{\ell,y_\ell}(b_\ell\mid i_\ell)=1.
\end{equation}
Set $\Theta_\ell=(D_\ell,(B_{\ell,y_\ell},w_{\ell,y_\ell})_{y_\ell})$
and $\Theta=(\Theta_\ell)_{\ell\in\mathsf R}$. In the completed real
Hilbert tensor product $\mathcal K_{\mathsf R}=\bigotimes_{\ell\in\mathsf R}\mathcal K_\ell$
of dimension $D_{\mathsf R}=\prod_{\ell\in\mathsf R}D_\ell$, use
\begin{equation}
u_{\boldsymbol y,\boldsymbol i}=\bigotimes_{\ell\in\mathsf R}u_{\ell,y_\ell,i_\ell},
\qquad
W_{\boldsymbol i}(\boldsymbol b\mid\boldsymbol y)
=\prod_{\ell\in\mathsf R}w_{\ell,y_\ell}(b_\ell\mid i_\ell),
\qquad \boldsymbol i\in\prod_{\ell\in\mathsf R}J_\ell .
\end{equation}
These vectors form a complete orthonormal basis. Finite basis expansions
approximate each factor of a simple tensor, and simple tensors span a
dense subspace. The indices are finite or countable, and
$\sum_{\boldsymbol b} W_{\boldsymbol i}(\boldsymbol b\mid\boldsymbol y)=1$.

\subsection{Direction catalogue and prefixes}

If $D_{\mathsf R}=2$, fix an isometry $V$ from $\mathcal K_{\mathsf R}$
onto the first coordinate plane of $\widehat{\mathcal K}_{\mathsf R}=\mathbb R^3$.
Otherwise $\widehat{\mathcal K}_{\mathsf R}=\mathcal K_{\mathsf R}$ and $V=I$.
The catalogue contains every unoriented unit direction, including nonproduct
directions and vectors of infinite support,
\begin{equation}
\Omega=\{[u]:u\in\widehat{\mathcal K}_{\mathsf R},\ \|u\|=1\},
\qquad [u]=\{u,-u\},\qquad
r_{\boldsymbol y,\boldsymbol i}=[Vu_{\boldsymbol y,\boldsymbol i}].
\end{equation}
Only the catalogue acquires an extra dimension in the planar case.

Index a fixed complete orthonormal reference basis $(u_i^*)$ of the
original $\mathcal K_{\mathsf R}$ by $J_{\mathsf R}$, starting at one
as above. The star labels a reference vector. This basis need not be a
readout basis. For every positive integer $L$ define
\begin{equation}
Q_L=\sum_{\substack{i\in J_{\mathsf R}\\i\le L}}\proj{u_i^*},\qquad
\mathcal T_{\mathsf R}=\{[Vu_i^*]:i\in J_{\mathsf R}\}
\cup\{[V(u_i^*+u_h^*)/\sqrt2]:i,h\in J_{\mathsf R},\ i<h\}.
\end{equation}
In finite dimension $Q_L=I$ once $L\ge D_{\mathsf R}$.

Before receiving $P$, prescribe bijections
$\beta_{\mathsf R}:J_{\mathsf R}\to\prod_\ell J_\ell$ and
$\iota_{\boldsymbol y}:J_{\mathsf R}\to J_{\mathsf R}$ for each allowed
dimension tuple and receiving input. Use the corresponding rule when
the dimensions have been chosen. Define the ordered readout and its prefixes by
\begin{equation}
\boldsymbol i_{\boldsymbol y}(s)=\beta_{\mathsf R}(\iota_{\boldsymbol y}(s)),
\qquad
F_L(\boldsymbol y)=\{\boldsymbol i_{\boldsymbol y}(s):1\le s\le L\},
\qquad L\in J_{\mathsf R}.
\end{equation}
All events and outputs at $\boldsymbol y$ use this same enumeration.
Every finite set of indices lies in some prefix. The set of mass
sequences is
$\mathcal N=\{(N_k)_{k\ge1}:N_k\in\mathbb N_{>0},\
N_k\le N_{k+1},\ N_k\to\infty\}$.
Fix the framework, reference basis, embedding and $N\in\mathcal N$
before choosing any finite test or dual coefficients.

\subsection{Common coordinates and finite duality}

Each occurrence of $(e,r)\in\mathcal E_j\times\Omega$ denotes the same real
variable $z_{e,r}$. The coordinate domain in every finite system is
\begin{equation}
0\le z_{e,r}\le q_e . \tag{D}\label{eq:sm-domain}
\end{equation}
It underlies all four families of rows.

\textit{UPC-1.} For every event, every orthonormal pair $u,v$ in
$\widehat{\mathcal K}_{\mathsf R}$ and every $\theta\in\mathbb R$, require
\begin{equation}
z_{e,[u]}+z_{e,[v]}=z_{e,[u_\theta]}+z_{e,[v_\theta]},
\qquad u_\theta=u\cos\theta+v\sin\theta,\quad
v_\theta=-u\sin\theta+v\cos\theta .
\end{equation}

\textit{UPC-2.} For every $k\ge1$, impose the unconditional reference mass bound
\begin{equation}
\sum_{a\in A_{j,x^0}}\sum_{\substack{i\in J_{\mathsf R}\\i\le N_k}}
 z_{a\mid x^0,[Vu_i^*]}\ge1-2^{-k}.
\label{eq:sm-mass}
\end{equation}

\textit{UPC-3.} For every $e=(a\mid x)$, receiving input $\boldsymbol y$,
output $\boldsymbol b$ and $L\in J_{\mathsf R}$, require
\begin{equation}
\sum_{\boldsymbol i\in F_L(\boldsymbol y)}
 W_{\boldsymbol i}(\boldsymbol b\mid\boldsymbol y)
 z_{e,r_{\boldsymbol y,\boldsymbol i}}
 \le P(a,\boldsymbol b\mid x,\boldsymbol y).
\label{eq:sm-upper}
\end{equation}
Nonnegativity and exhaustion make this equivalent to testing every finite
subset of indices.

\textit{UPC-4.} For every $x\in X_j$ and $r\in\mathcal T_{\mathsf R}$,
require a common sum,
\begin{equation}
\sum_{a\in A_{j,x}}z_{a\mid x,r}
=\sum_{a\in A_{j,x^0}}z_{a\mid x^0,r}.
\end{equation}

Take any finite family $\mathscr I$ of these rows. Merge repeated
coordinates, retain their nonnegativity and add one upper bound per
coordinate. Multiply lower-bound inequalities by $-1$, then add a
separate nonnegative slack to each upper-bound inequality. In particular
each coordinate contributes $z_{e,r}+t_{e,r}=q_e$, and the mass row becomes
$-\sum z+s=-(1-2^{-k})$. Write the system as
$A_{\mathscr I}\boldsymbol v=b_{\mathscr I}(P)$ with
$A_{\mathscr I}\in\mathbb R^{m_{\mathscr I}\times n_{\mathscr I}}$ and
$\boldsymbol v\in\mathbb R_{\ge0}^{n_{\mathscr I}}$. The row count includes
the added upper bounds. Define
\begin{equation}
\UPCmin(P;\Theta,N,j)\quad\Longleftrightarrow\quad
\forall\mathscr I\ \forall\lambda\in\mathbb R^{m_{\mathscr I}}:\quad
A_{\mathscr I}^{\mathsf T}\lambda\ge0
\ \Longrightarrow\ \lambda^{\mathsf T} b_{\mathscr I}(P)\ge0 .
\label{eq:sm-dual}
\end{equation}
The dual vector has unrestricted sign. The framework and mass sequence
are parameters of this predicate.

\section{Normal conditional ensembles}\label{sec:fixed}

\subsection{Lemma 1. From finite tests to a global common completion}

Equation~\eqref{eq:sm-dual} holds if and only if one assignment on
$\mathcal E_j\times\Omega$ satisfies (D) and all four families simultaneously.

For a fixed finite family the right-hand side $b_{\mathscr I}(P)$ must lie
in the cone generated by the columns of $A_{\mathscr I}$. This cone is
closed and convex. If the point lies outside, separation gives a vector
nonnegative on the cone and strictly negative on the point. Conversely,
a nonnegative combination of columns pairs nonnegatively with every such
dual vector. This is the finite Farkas alternative~\cite{Bertsimas}.
The empty family is feasible.

In the product topology, $K=\prod_{e,r}[0,q_e]$ is compact by Tychonoff's
theorem~\cite{Munkres}, including for uncountably many directions. A zero
marginal contributes singleton factors. Each row is closed in $K$ because
it involves only finitely many coordinates. A solution for a finite family
extends to a point of $K$ by setting unused coordinates to zero.
The row sets thus have the finite intersection property and intersect
globally. This argument requires neither a sequence of nested solutions
nor continuity in $r$. Restricting a global point to any finite family
and restoring slacks proves the converse. The same proof works for any
finite-support linear equalities and nonstrict inequalities with variables
in prescribed nonempty compact intervals, after translation by the left
endpoints.

\subsection{Lemma 2. Positive trace-class representation}

Given a common completion, each event determines a unique bounded positive
real operator $S_e$ on $\widehat{\mathcal K}_{\mathsf R}$ with
$z_{e,[u]}=\langle u,S_eu\rangle$ for every unit $u$. Its compression
$\omega_e=V^*S_eV$ is positive trace class and satisfies
\begin{equation}
\Tr\omega_e=q_e,\qquad
\sum_{a\in A_{j,x}}\omega_{a\mid x}=\rho_{\mathsf R},\qquad
\Tr\rho_{\mathsf R}=1,\qquad
\Tr(Q_{N_k}\rho_{\mathsf R})\ge1-2^{-k}\quad(k\ge1).
\label{eq:sm-saturation}
\end{equation}

\textit{Finite subspaces.}
Fix $e$. On each finite-dimensional subspace the sum of direction values
over an orthonormal basis is independent of the basis. Indeed, successive
Givens rotations eliminate the subdiagonal entries of the orthogonal
change-of-basis matrix~\cite{Golub}. The remaining triangular orthogonal
matrix is a diagonal sign matrix. UPC-1 preserves the sum at every step,
and signs drop out. No infinite sequence of rotations is needed.

On a finite-dimensional real subspace $L$ of dimension at least three,
a nonnegative function on all unit directions with a constant finite
orthonormal basis sum is the quadratic form of a unique positive symmetric
operator~\cite{Gleason,Cooke}. To use the projection-measure version of
Gleason's theorem, assign each subspace of $L$ its basis sum. This is
well defined by the preceding argument. Orthogonal additivity follows by
joining bases, and countable additivity follows because only finitely many
orthogonal subspaces can be nonzero in $L$. Divide by the total mass when
positive. If the total is zero, extension of any unit vector to a basis
shows its value vanishes. The result gives $0\le S_{e,L}\le q_e I$ by
(D). No countable additivity assumption on the full infinite-dimensional
catalogue has entered.
For a real readout plane we apply this argument in the enlarged
three-dimensional catalogue and compress to the plane. Fiorentino and
Weigert~\cite{FiorentinoWeigert2026Gleason} treat a physical qubit by
requiring its probabilities to agree in isolation and as part of a
composite quantum system.

\textit{Polarization.}
For $L\subseteq L'$ these representations obey
$S_{e,L}=P_L S_{e,L'}|_L$ with $P_L$ the orthogonal projection onto $L$,
by uniqueness of the restricted quadratic form. Define
\begin{equation}
g(0)=0,\qquad g(t)=\|t\|^2 z_{e,[t/\|t\|]}\quad(t\ne0),\qquad
B(h,k)=\tfrac14[g(h+k)-g(h-k)] .
\end{equation}
Every finite list of vectors, including vectors of infinite support, lies
in one such $L$. On it $B(h,k)=\langle h,S_{e,L}k\rangle$.
Consequently $B$ is globally symmetric, real bilinear, positive and
bounded by $|B(h,k)|\le q_e\|h\|\|k\|$. Riesz representation of
$h\mapsto B(h,k)$ gives a vector $S_e k$~\cite{Conway}. Uniqueness and
the bound give a linear operator $0\le S_e\le q_e I$. Polarization gives
uniqueness for the specified completion.

\textit{Trace bound.}
On the original space choose one receiving input $\boldsymbol y$, and let
$h_s=u_{\boldsymbol y,\boldsymbol i_{\boldsymbol y}(s)}$. Summing
Eq.~\eqref{eq:sm-upper} over the outputs at the same prefix yields
\begin{equation}
\sum_{s\le L}\|\omega_e^{1/2} h_s\|^2
=\sum_{s\le L} z_{e,[Vh_s]}
\le\sum_{\boldsymbol b}P(a,\boldsymbol b\mid x,\boldsymbol y)=q_e .
\end{equation}
Use the last prefix in finite dimension or the increasing limit otherwise.
Completeness of this readout basis makes $\omega_e^{1/2}$ Hilbert--Schmidt.
Hence $\omega_e$ is positive trace class with
$\Tr\omega_e=\|\omega_e^{1/2}\|_{\rm HS}^2\le q_e$~\cite{Simon}.
We can now evaluate traces in the reference basis.

\textit{Common sum and trace saturation.}
For $\Delta_x=\sum_a\omega_{a\mid x}-\sum_a\omega_{a\mid x^0}$,
with each sum over its own output set, write
$\Delta_{ih}=\langle u_i^*,\Delta_x u_h^*\rangle$.
UPC-4 first gives $\Delta_{ii}=0$ and then
$0=(\Delta_{ii}+\Delta_{hh})/2+\Delta_{ih}$ for $i<h$.
The latter identity uses real symmetry. In a general complex Hermitian
matrix these tests would miss imaginary off-diagonal entries.
Boundedness and density of the finite spans imply $\Delta_x=0$.
Write the common sum as $\rho_{\mathsf R}$.
Equation~\eqref{eq:sm-mass} now gives the last inequality of
Eq.~\eqref{eq:sm-saturation}. Since each such prefix mass is at most the
total trace, taking $k\to\infty$ gives
\begin{equation}
1\le \Tr\rho_{\mathsf R}=\sum_a\Tr\omega_{a\mid x}\le\sum_a q_{a\mid x}=1 .
\end{equation}
The nonnegative deficits $q_e-\Tr\omega_e$ therefore vanish separately.
In particular, $q_e=0$ implies $\omega_e=0$.

For $D_{\mathsf R}=2$ all these conclusions concern the compression.
Replacing $S_e$ by $V\omega_e V^*$ preserves the readouts, reference
masses and common sum, though it can change the catalogue values off the
plane. For instance, $\operatorname{diag}(1,0,1)$ and
$\operatorname{diag}(1,0,0)$ have the same planar compression.

\subsection{Lemma 3. Readout effects and normal limits}

On the real spaces or their complexifications, define
\begin{align}
E^{(\ell)}_{b_\ell\mid y_\ell}
&=\sum_{i_\ell\in J_\ell}w_{\ell,y_\ell}(b_\ell\mid i_\ell)
\proj{u_{\ell,y_\ell,i_\ell}},\qquad
M_{\boldsymbol b\mid\boldsymbol y}=\bigotimes_{\ell\in\mathsf R}
 E^{(\ell)}_{b_\ell\mid y_\ell},\\
M_L&=\sum_{\boldsymbol i\in F_L(\boldsymbol y)}
 W_{\boldsymbol i}(\boldsymbol b\mid\boldsymbol y)\proj{u_{\boldsymbol y,\boldsymbol i}} .
\end{align}
For a vector with basis coefficients $c_i$ the squared norm of a local
series tail acting on the vector is bounded by $\sum_{i>L}|c_i|^2$.
Each effect is therefore a strong limit of positive contractions, and
the sum over outcomes is $I$ by kernel normalization. The same argument
in the product basis gives $0\le M_L\uparrow M_{\boldsymbol b\mid\boldsymbol y}\le I$
strongly, with $\sum_{\boldsymbol b}M_{\boldsymbol b\mid\boldsymbol y}=I$.
Even the identity in infinite dimension need not be approximated in
operator norm by these prefixes.

For positive trace-class $S=\sum_n s_n\proj{g_n}$ in its spectral
decomposition~\cite{ReedSimon,Simon}, each finite spectral sum admits
termwise passage to the strong limit. The tail in the trace pairing is
bounded uniformly by $\sum_{n>m}s_n$ after $m$ terms. Hence
\begin{equation}
\Tr(SM_{\boldsymbol b\mid\boldsymbol y})=\sup_L\Tr(SM_L)
=\sum_{\boldsymbol i}W_{\boldsymbol i}(\boldsymbol b\mid\boldsymbol y)
 \langle u_{\boldsymbol y,\boldsymbol i},S u_{\boldsymbol y,\boldsymbol i}\rangle .
\label{eq:sm-normal}
\end{equation}
Taking unit weights in the reference basis also gives
$\Tr(SQ_L)\uparrow\Tr S$. Conversely, a real projective measurement
admits a readout framework by joining orthonormal bases of the projection
ranges and assigning each index its outcome deterministically. Zero
projections need no indices. Different inputs may have different bases.

\subsection{Lemma 7. Reverse witnesses and a common mass sequence}

Let $\mathcal H_{\mathsf R}^{\rm aux}=(\mathcal K_{\mathsf R})_{\mathbb C}$.
An operator is real if it commutes with the specified conjugation.
A \emph{compatible normal conditional ensemble} is a family of real positive
trace-class $\omega_e$ on this complexification satisfying, for all labels,
\begin{align}
\Tr\omega_e&=q_e,\qquad
\sum_{a\in A_{j,x}}\omega_{a\mid x}=\rho_{\mathsf R},\qquad
\Tr\rho_{\mathsf R}=1,\label{eq:sm-sum}\\
\Tr(\omega_e M_{\boldsymbol b\mid\boldsymbol y})
&=P(a,\boldsymbol b\mid x,\boldsymbol y).
\label{eq:sm-exact}
\end{align}
The sum is independent of $x$, and $M$ is complexified.
For such an ensemble take, for every catalogue unit vector $u$,
\begin{equation}
R_u=V^*\proj{u}V,\qquad z_{e,[u]}=\Tr(\omega_eR_u).
\label{eq:sm-reverse}
\end{equation}
Since $0\le R_u\le I$, (D) holds. An orthonormal pair and its rotation
have the same sum of projections, giving UPC-1. The nonnegative partial
sums in Eq.~\eqref{eq:sm-normal} give UPC-3. The sum over $a$ is
$\Tr(\rho_{\mathsf R}R_u)$ on the entire catalogue, giving UPC-4.
The remaining UPC-2 holds precisely when the common sum satisfies
the prescribed bounds in Eq.~\eqref{eq:sm-saturation}. With these bounds,
Lemma~1 yields all finite dual tests.

If $N$ may be chosen, consider any nonempty finite family of pivots with
such ensembles on their respective receiving spaces. For each pivot $j$
and $k\ge1$, normal convergence of the reference projections gives
a finite length $L_{j,k}$ attaining at least $1-2^{-k}$ in the corresponding
common sum. Starting at $N_0=0$, let
\begin{equation}
N_k=\max\{k,N_{k-1},\max_j L_{j,k}\}.
\label{eq:sm-common-N}
\end{equation}
Monotonicity of the projections gives every required lower bound with this
one $N\in\mathcal N$. The completions can differ across pivots.

\subsection{Theorem 1. Fixed-framework equivalence}

For the data of Sec.~\ref{sec:data} and each prescribed $N\in\mathcal N$,
$\UPCmin(P;\Theta,N,j)$ holds if and only if a compatible normal conditional
ensemble exists whose common sum satisfies
$\Tr(Q_{N_k}\rho_{\mathsf R})\ge1-2^{-k}$ for every $k\ge1$.
Consequently $\exists N\in\mathcal N:\UPCmin(P;\Theta,N,j)$ is equivalent
to existence of a compatible normal conditional ensemble.

For the forward implication, Lemmas~1 and 2 give the common completion,
Eq.~\eqref{eq:sm-sum} and all the prescribed bounds on the original real
space. The product bases identify its complexification with the completed
complex tensor product of the complexified factors. A real positive
symmetric operator remains positive since its quadratic form on $h+ik$
is the sum of those on the real vectors $h,k$. Its trace is unchanged
in the same basis.

Fix $e=(a\mid x)$ and $\boldsymbol y$. By Lemma~3 and UPC-3,
\begin{equation}
l_{\boldsymbol b}=\Tr(\omega_e M_{\boldsymbol b\mid\boldsymbol y})
=\sup_{L\in J_{\mathsf R}}\sum_{\boldsymbol i\in F_L(\boldsymbol y)}
W_{\boldsymbol i}(\boldsymbol b\mid\boldsymbol y)z_{e,r_{\boldsymbol y,\boldsymbol i}}
\le P(a,\boldsymbol b\mid x,\boldsymbol y).
\end{equation}
The two sides have the same sum over $\boldsymbol b$ because
$\sum_{\boldsymbol b}l_{\boldsymbol b}=\Tr\omega_e=q_e$.
Thus each of the finitely many nonnegative differences vanishes.
This proves Eq.~\eqref{eq:sm-exact}, even for $q_e=0$, without division
by an event probability. Lemma~7 proves the converse for the same $N$
and supplies a sequence when one is free to choose it.

The theorem does not require an injective readout. For example, a single
event of probability one and a two-dimensional computational basis readout
give identical probabilities for the real states
$\tfrac12\left(\begin{smallmatrix}1&t\\t&1\end{smallmatrix}\right)$
with $|t|\le1$. A given completion fixes the compressed operators, while
the observed table may admit many completions.

Section~\ref{sec:limits} illustrates why the sequence may depend on
the table and must precede the finite tests.

\section{Calibrated spatial representation}\label{sec:cal}

\subsection{Physical systems and fixed tests}

Fix a finite nonempty set of physical parties
$\mathsf S=\mathsf U\sqcup\mathsf B$ and a dimension class
$\tau\in\{\mathrm{fin},\mathrm{normal}\}$. Physical Hilbert spaces are nonzero and
complex. The first class allows all finite dimensions, including one. The
second also allows separable infinite-dimensional spaces. Tensor products
are completed spatial tensor products, with empty product $\mathbb C$.
For an allowed space $\mathcal H$ write
\[
 \mathcal D^\tau(\mathcal H)
 =\{\rho\in\mathcal T_1(\mathcal H):\rho\succeq0,\ \Tr\rho=1\},
\]
where $\mathcal T_1$ denotes the trace class. The allowed real readout
dimensions are
$\mathfrak D_{\mathrm{fin}}=\{2,3,\ldots\}$ and
$\mathfrak D_{\mathrm{normal}}=\mathfrak D_{\mathrm{fin}}\cup\{\aleph_0\}$.
A free party's physical and readout dimensions may differ.

Each free party $\ell\in\mathsf U$ has a finite nonempty input set
$X_\ell$. A realization selects its space $\mathcal H_\ell$ and a local
positive operator-valued measure (POVM) for each input. The effects are
bounded, positive, and sum to the identity. Every input throughout this
section has a finite nonempty outcome set. A projection-valued measure
(PVM) consists of mutually orthogonal projections summing to the
identity. Zero projections are allowed. A single outcome has effect $I$.

When $\mathsf B\ne\varnothing$, fix the physical spaces and bases of its
parties and the PVM family $\mathcal T_{\mathsf B}=(T_{b\mid v})$ on
$\mathcal H_{\mathsf B}=\bigotimes_{\ell\in\mathsf B}\mathcal H_\ell$
before specifying $P$. The family has a nonempty finite or countably
infinite input set. The entire fixed calibration block counts as one
test block for no-signaling. Its PVMs may be joint measurements.
For a full family of products of local tests one can also take marginals
over physical labels. Without a fixed block we require at least two
free parties. Under full calibration $\mathsf U=\varnothing$ and even
a single physical system is allowed.

The set $\mathcal Q_{\rm cal}^{\tau}(\mathsf U,\mathsf B;\mathcal T_{\mathsf B})$
consists of the tables obtained from one choice of free spaces and
measurements and one normal state
$\rho\in\mathcal D^\tau(\bigotimes_{\ell\in\mathsf S}\mathcal H_\ell)$
by the rule
\begin{equation}\label{eq:cal-physical}
 P(\boldsymbol a,b\mid\boldsymbol x,v)
 =\Tr\!\left[\rho\left(
 \bigotimes_{\ell\in\mathsf U} E^{(\ell)}_{a_\ell\mid x_\ell}
 \otimes T_{b\mid v}\right)\right]
\end{equation}
simultaneously for all labels. Omit factors and labels on an empty side.
Summing over any test block replaces its effect by the identity, giving
normalization and no-signaling. The same argument applies within a
product test. The fixed readout
$\Phi_{\mathcal T}(X)=(\Tr(XT_{b\mid v}))_{b,v}$ is real linear on
self-adjoint trace-class operators and affine on states. Injectivity on
that operator domain is tomographic completeness. The representation
below allows noninjective readouts.

\subsection{Normal GHJW reconstruction}

\textit{Lemma 4.}
On a finite-dimensional or separable complex receiver space
$\mathcal H_{\mathsf R}^{\rm aux}$, let positive trace-class operators
$\omega_{a\mid x}$ have a common sum
$\sum_a\omega_{a\mid x}=\rho_{\mathsf R}$ of trace one. Here the input
set may be any nonempty set, with finitely many outcomes per input.
There exist a pivot of dimension $\operatorname{rank}\rho_{\mathsf R}$,
a common unit purification $\Psi$, and POVMs $E_{a\mid x}$ such that
\begin{equation}\label{eq:cal-ghjw}
 \omega_{a\mid x}
 =\Tr_j[(E_{a\mid x}\otimes I)\proj{\Psi}].
\end{equation}
If the operators are real in the prescribed conjugation, the purification
and measurements can all be chosen real.

\textit{Proof.}
We give the factorization and trace-norm limit in the
Gisin--Hughston--Jozsa--Wootters (GHJW) construction
\cite{HJW,Douglas,Simon}. On the support of $\rho_{\mathsf R}$ use
its positive eigenvalues $\lambda_k$ and an isometry $U$ from the
spectral index space onto that support. Write
$\rho_{\mathsf R}=U\Lambda U^*$,
$\Lambda=\operatorname{diag}(\lambda_k)$, and $T=\Lambda^{1/2}$.
For each event, $0\preceq\omega_{a\mid x}\preceq\rho_{\mathsf R}$
implies that $\omega_{a\mid x}$ vanishes on the kernel of the common sum.
Thus $S=U^*\omega_{a\mid x}U$ satisfies
$USU^*=\omega_{a\mid x}$ and $0\preceq S\preceq\Lambda$.
Since $T$ is injective and its range contains all finite-support vectors,
\[
 B(Tv)=S^{1/2}v,\qquad \|B(Tv)\|^2\le\|Tv\|^2
\]
defines a contraction on a dense range. Extend it by continuity.
Then $F_{a\mid x}=B^*B$ is a positive contraction and
$S=TF_{a\mid x}T$. By density,
$T(\sum_a F_{a\mid x}-I)T=0$ gives $\sum_a F_{a\mid x}=I$.
This step avoids an inverse of $T$ at infinite rank.

Take the spectral index space as the pivot and put
\[
 \Psi=\sum_k\sqrt{\lambda_k}\ket{k}\otimes U\ket{k},
 \qquad E_{a\mid x}=F_{a\mid x}^{\mathsf T}.
\]
The series converges in norm to a unit vector. Transposition of the
self-adjoint effects is basis conjugation and preserves positivity and
the identity sum. Let $P_L$ project onto the first $L$ spectral indices,
$T_L=P_LT$ and $\Psi_L=(P_L\otimes I)\Psi$. In the partial trace,
the coefficient of $U\ket{k}\bra{l}U^*$ for $k,l\le L$ is
$\sqrt{\lambda_k\lambda_l}\bra{l}E_{a\mid x}\ket{k}
=\sqrt{\lambda_k\lambda_l}\bra{k}F_{a\mid x}\ket{l}$.
Hence the truncated right-hand side of Eq.~\eqref{eq:cal-ghjw} is
$UT_LF_{a\mid x}T_LU^*$.

For $\delta_L=\sum_{k>L}\lambda_k$ one has
$\|\Psi-\Psi_L\|=\|T-T_L\|_{\mathrm{HS}}=\sqrt{\delta_L}$.
Changing one factor at a time, using
$\|\ket{u}\bra{v}\|_1=\|u\|\|v\|$ and
$\|AB\|_1\le\|A\|_{\mathrm{HS}}\|B\|_{\mathrm{HS}}$, gives
\[
 \|\proj{\Psi}-\proj{\Psi_L}\|_1\le2\sqrt{\delta_L},
 \qquad
 \|TFT-T_LFT_L\|_1\le2\sqrt{\delta_L},
 \qquad F=F_{a\mid x}.
\]
Left multiplication by a contraction and partial trace both contract
the trace norm, the latter by duality with $A\mapsto I\otimes A$.
Taking the limit proves Eq.~\eqref{eq:cal-ghjw}. If every conditional
operator is real, each nonzero eigenspace of the common sum has a real
orthonormal basis. In these bases $U,T,S^{1/2}$ are real, as is $B$
first on the dense range and then on its closure. Thus $F$, its transpose,
and $\Psi$ are real. The receiver factors are unchanged.

\subsection{Shared-sign realification and decoding}

\textit{Lemma 5.}
The following form of multipartite realification
\cite{McKague,Renou,Weilenmann} preserves every probability in
Eq.~\eqref{eq:cal-physical}. Treat each free party as one representation
block and the entire nonempty fixed calibration block as one more.
For basis conjugation $C$ set $\overline T=CTC$. Define
\[
 \ket{\pm_i}=(\ket{0}\pm i\ket{1})/\sqrt{2},\qquad
 P_\pm=\proj{\pm_i},\qquad J_\pm v=v\otimes\ket{\pm_i},
 \qquad
 \mathcal R(T)=T\otimes P_++\overline T\otimes P_- .
\]
For bounded self-adjoint $T$ this is a real self-adjoint operator.
Indeed, conjugation interchanges the two orthogonal sectors and
$P_++P_-=I$. Their direct sum preserves positivity, the identity,
orthogonal projections, and POVM and PVM completeness. It doubles the
trace of a positive trace-class input. For $s\ge1$ representation blocks
the normalized state is instead given, up to reordering factors, by
\begin{equation}\label{eq:cal-sign}
 \mathcal R_{\rm state}^{(s)}(\rho)
 =\tfrac12\bigl(\rho\otimes P_+^{\otimes s}
                +\overline\rho\otimes P_-^{\otimes s}\bigr).
\end{equation}
It is real, positive, trace class, and of trace one. In pairing it with
$\bigotimes_\ell\mathcal R(T_\ell)$ for bounded self-adjoint $T_\ell$,
orthogonality removes all mismatched signs. The two surviving terms
are conjugate and the original expectation is real. Each contributes
half of $\Tr[\rho\bigotimes_\ell T_\ell]$. Finite block dimensions double,
and infinite-dimensional separable spaces remain separable.

\textit{The fixed calibration block.}
Let $\widetilde{\mathcal H}_{\mathsf B}
=\mathcal H_{\mathsf B}\otimes\mathbb C^2$ with product conjugation
$\widetilde C_{\mathsf B}$. Its fixed vectors form a real Hilbert space
of real dimension $2\dim\mathcal H_{\mathsf B}$, countable in the
infinite-dimensional case. Before $P$ is given, choose one surjective
real isometry
\[
 \iota_{\mathsf B}\colon\mathcal K_{\mathsf B}^{\rm cal}
 =\ell^2(J_{\mathsf B},\mathbb R)
 \longrightarrow\operatorname{Fix}(\widetilde C_{\mathsf B}).
\]
An orthonormal basis of fixed vectors gives such an isometry. Its complex
extension $\iota_{\mathsf B,\mathbb C}$ is unitary and intertwines the
conjugations. For every $v$ pull back the restricted real projections
\[
 E_{b\mid v}^{\rm cal}
 =\iota_{\mathsf B}^*\bigl(\mathcal R(T_{b\mid v})
       \big|_{\operatorname{Fix}(\widetilde C_{\mathsf B})}\bigr)
       \iota_{\mathsf B}.
\]
Take the union of real orthonormal bases of their ranges for each input.
Assign each basis slot deterministically to its projection's outcome.
Zero projections use no slots. These ordered bases and weights, fixed
before $P$, define $\Theta_{\mathsf B}^{\rm cal}$. All inputs use the
same $\iota_{\mathsf B}$ even when their bases differ. The auxiliary bases
need no product structure inside $\mathsf B$.

The fixed PVM assumption matters. Effects obtained by stochastic
processing of a single basis commute within one input. For instance,
take three coplanar unit vectors $n_i$ at mutual angles $120^\circ$
and the Pauli triple $\boldsymbol\sigma$. The qubit effects
$(I+n_i\cdot\boldsymbol\sigma)/3$ have eigenvalues $0,2/3$ and sum to
$I$. The first two have commutator
$2i(n_1\times n_2)\cdot\boldsymbol\sigma/9\ne0$, which survives in the
positive-sign sector. This POVM has no such direct readout in the
prescribed coordinates.

\textit{Decoding on a restricted domain.}
Let $\mathcal H_{\mathsf L}$ carry a fixed conjugation, using
$\mathbb C$ when there is no external system. For real self-adjoint
trace-class $X$ on $\mathcal H_{\mathsf L}\otimes\widetilde{\mathcal H}_{\mathsf B}$
put
\[
 X_\pm=(I_{\mathsf L}\otimes J_\pm^*)X(I_{\mathsf L}\otimes J_\pm),
 \qquad \Dec_{\mathsf L}(X)=2X_+ .
\]
Compression preserves positivity and trace class. Reality gives
$X_-=\overline{X_+}$, so $\Tr X=2\Tr X_+$. Thus decoding is real
linear, positive, and trace preserving on this domain. For real bounded
self-adjoint $M$ and any bounded self-adjoint $T$, the off-diagonal
sector blocks have zero trace pairing and the two diagonal pairings
are real and conjugate. Consequently
\begin{equation}\label{eq:cal-dual}
 \Tr[X(M\otimes\mathcal R(T))]
 =\Tr[\Dec_{\mathsf L}(X)(M\otimes T)] .
\end{equation}
With no external system this is $\Dec(X)=2J_+^*XJ_+$. The construction
does not require postselection. Its trace and pairing identities depend
on the stated reality conditions.

\subsection{Common-embedding Naimark dilation}

\textit{Lemma 6.}
For a finite nonempty family of real POVMs with finite outcome sets
on a finite-dimensional or separable real Hilbert space $\mathcal K$,
one isometry $J$ into $\mathcal L=\mathcal K\otimes\mathbb R^d$
suffices to compress a PVM for each input to the corresponding POVM.
Here $d$ is the largest outcome count. We use the common-embedding
form of Naimark dilation \cite{Paulsen,Blueprint} and give an explicit
real reflection.

\textit{Proof.}
For each $x$, relabel its outcomes by a subset of
$[d]=\{0,\ldots,d-1\}$ and pad with zero effects. Define
\[
 Jv=v\otimes\ket{0},\qquad
 W_xv=\sum_{a\in[d]}E_{a\mid x}^{1/2}v\otimes\ket{a},\qquad
 A_x=J^*W_x=W_x^*J=E_{0\mid x}^{1/2}.
\]
The positive square roots are real. Completeness gives $W_x^*W_x=I$.
For $T_x=J+W_x$, the operator $I+A_x\succeq I$ has a bounded inverse,
and we set
\[
 U_x=T_x(I+A_x)^{-1}T_x^*-I_{\mathcal L}.
\]
Since $T_x^*T_x=2(I+A_x)$ and $T_x^*J=I+A_x$, multiplication gives
$U_x^*=U_x$, $U_x^2=I_{\mathcal L}$, and $U_xJ=T_x-J=W_x$.
Thus $U_x$ is real orthogonal. The PVM with projections
$\Pi_{a\mid x}=U_x^*Q_aU_x$, $Q_a=I_{\mathcal K}\otimes\proj{a}$,
satisfies
\[
 J^*\Pi_{a\mid x}J=W_x^*Q_aW_x=E_{a\mid x}.
\]
Padded projections may be nonzero on $\mathcal L$ even though they
compress to zero. Merge them into one actual outcome of that input
and restore its labels. Orthogonality and completeness persist and
the compression does not change. If $d=1$, $W_x=J$ and the only
projection is $I$. The space has dimension $d\dim\mathcal K$ and
remains separable. The PVMs for different inputs need not commute.

Apply the construction separately to each free party, using its own
$d_\ell=\max_x|A_{\ell,x}|$. For this paragraph write $J_\ell$ for
its isometry. With $J_{\rm tot}=(\bigotimes_{\ell\in\mathsf U}J_\ell)
\otimes I_{\rm cal}$, omitting the final factor when appropriate,
the embedded state $J_{\rm tot}\rho J_{\rm tot}^*$ remains real,
positive, trace class, and normalized for any real normal state $\rho$.
Compressing a product of the new free projections and the unchanged
calibrated effect by $J_{\rm tot}$ recovers the product of the old
effects. Cyclicity of the trace thus preserves all probabilities at once.

\subsection{The pivot quantifiers}

For each possible dimension tuple prescribe the product-basis
numbering and the input-dependent enumeration rules before $P$ is
given. Free frameworks have dimensions in $\mathfrak D_\tau$.
For the chosen frameworks fix the reference bases, embeddings,
direction catalogues, and a reference input for each pivot. Write
$\mathrm{UPC}_j(P;\Theta,N)=\UPCmin(P;\Theta,N,j)$ for the predicate
including (D).

Suppose $\mathsf U\ne\varnothing$. For a specified pivot $j\in\mathsf U$
let $\mathsf F=\mathsf U\setminus\{j\}$. The receivers $\mathsf R(j)$
are the parties in $\mathsf F$ and, when present, the single fixed
calibration block. The framework $\Theta_{\mathsf R(j)}$ includes its
prescribed $\Theta_{\mathsf B}^{\rm cal}$ whenever present. On
no-signaling tables define
\begin{align}
 P\in\mathcal M_{\rm UPC}^{\tau,j}
 &\iff \exists(\Theta_\ell)_{\ell\in\mathsf F}\ \exists N\in\mathcal N:
 \quad\mathrm{UPC}_j(P;\Theta_{\mathsf R(j)},N),
 \label{eq:cal-single}\\
 P\in\mathcal M_{\rm UPC}^{\tau}
 &\iff \exists(\Theta_\ell)_{\ell\in\mathsf U}\ \exists N\in\mathcal N\,
 \forall j\in\mathsf U:
 \quad\mathrm{UPC}_j(P;\Theta_{\mathsf R(j)},N).
 \label{eq:cal-all}
\end{align}
In Eq.~\eqref{eq:cal-all} each pivot removes its own framework from
one common family. Both that family and $N$ may depend on $P$ and
precede every finite row family and dual vector. By Lemma~1 the
remaining quantifiers are $\forall j\in\mathsf U\ \exists z^{(j)}$
satisfying (D) and UPC-1 through UPC-4 for that pivot. The receiver
spaces, catalogues, and completions may differ among pivots.

If $\mathsf U=\varnothing$, set $\mathsf F=\varnothing$ and introduce
a formal pivot $j_*$ with one
input $x^0=x_*$ and one outcome $a_*$. Put
$\widehat P(a_*,b\mid x_*,v)=P(b\mid v)$ and define
\begin{equation}\label{eq:cal-formal}
 \mathcal M_{\rm UPC}^{\tau,j_*}=\mathcal M_{\rm UPC}^{\tau}
 =\{P:\exists N\in\mathcal N,\,
 \mathrm{UPC}_{j_*}(\widehat P;\Theta_{\mathsf B}^{\rm cal},N)\}.
\end{equation}
This choice tests a single event of probability one without adding
a physical party. UPC-4 is then an identity. For a one-dimensional
physical block the auxiliary real dimension is two, so the catalogue
is three-dimensional and the readouts use the original plane.

\subsection{Proof of the calibrated representation}

\textit{Theorem 2.}
For every fixed interface above and every allowed pivot $j$,
\begin{equation}\label{eq:cal-theorem}
 \boxed{\mathcal M_{\rm UPC}^{\tau,j}
 =\mathcal M_{\rm UPC}^{\tau}
 =\mathcal Q_{\rm cal}^\tau(\mathsf U,\mathsf B;\mathcal T_{\mathsf B}).}
\end{equation}

\textit{One pivot yields a physical realization.}
For a single witness, Theorem~1 gives real positive trace-class
operators $\omega_e$ of traces $q_e$, with exact readouts and a
common sum of trace one. Complexifying the real receiver space
identifies it with the complex tensor product of the complexified
factors via a product basis. For a real symmetric operator its
quadratic form on $u+iv$ is the sum of its forms on $u$ and $v$.
Positivity persists and evaluation in the same basis preserves the
trace. By Lemma~3 the free receivers have real POVMs, with product
effect denoted by $M_{\mathsf F}$, equal to $1$ when $\mathsf F$ is
empty.

When $\mathsf B\ne\varnothing$, transport the ensemble and tests by
$W=I_{\mathsf F}\otimes\iota_{\mathsf B,\mathbb C}$, giving
$X_e=W\omega_eW^*$ and calibrated effects $\mathcal R(T_{b\mid v})$.
The operators $X_e$ are real self-adjoint trace class. Set
$\sigma_e=\Dec_{\mathsf F}(X_e)$. By Lemma~5 these are positive
with traces $q_e$ and have a common sum given by decoding the
transported common sum. As $M_{\mathsf F}$ is real, Eq.~\eqref{eq:cal-dual}
gives
\[
 \Tr[\sigma_e(M_{\mathsf F}\otimes T_{b\mid v})]
 =\Tr[X_e(M_{\mathsf F}\otimes\mathcal R(T_{b\mid v}))],
\]
the required joint probability. The original physical tensor factors
within $\mathsf B$ are thereby restored. Without a fixed block take
the complexified $\sigma_e=\omega_e$ directly. A zero-probability
event has $\sigma_e=0$ in either case.

For a physical pivot, Lemma~4 applied to the resulting, possibly
complex, conditional ensemble gives a common purification and pivot
POVMs while leaving all receiver factors intact. The pivot dimension
is the rank of the common sum, allowed by $\tau$. In particular, when
there is just one free party and a fixed block,
$\{\sigma_{a\mid x}\}_{a,x}$ is a steering assemblage on
$\mathcal H_{\mathsf B}$ and
$P(a,b\mid x,v)=\Tr(\sigma_{a\mid x}T_{b\mid v})$.
With a formal pivot the unique decoded operator is already a physical
state. In each case Eq.~\eqref{eq:cal-physical} follows.

\textit{One physical realization yields all pivots.}
Start with one realization of Eq.~\eqref{eq:cal-physical}. Apply
Lemma~5 to its state and all tests with
$s=|\mathsf U|+\mathbf 1_{\{\mathsf B\ne\varnothing\}}$ in
Eq.~\eqref{eq:cal-sign}. On the real fixed spaces dilate the free
POVMs by Lemma~6, with a common embedding for all inputs of each
party. Keep the fixed calibration block unchanged. These steps
preserve the dimension class. Choose a real coordinate isometry for
each free party and form an ordered basis for each input from bases
of the PVM ranges, with deterministic outcome assignments. Use the
prescribed $\iota_{\mathsf B}$ and readouts on the fixed block.
Pulling back both state and effects now supplies one real normal
state $\widehat\rho$ and one family of frameworks for every pivot.

Move any physical pivot $j$ to the first position and use its
event projection $\Pi^{(j)}_e$ to define
\begin{equation}\label{eq:cal-condition}
 \omega^{(j)}_e
 =\Tr_j[(\Pi^{(j)}_e\otimes I)\widehat\rho(\Pi^{(j)}_e\otimes I)].
\end{equation}
Compression and partial trace preserve positivity, reality, and
trace class. By cyclicity and idempotence, for every bounded
receiver operator $A$,
\[
 \Tr(\omega^{(j)}_e A)
 =\Tr[\widehat\rho(\Pi^{(j)}_e\otimes A)].
\]
Taking $A=I$ gives trace $q_e$, and taking the receiver readout
effects gives the exact probabilities. Summing over pivot outputs
for all $A$ gives the common sum
$\rho_{\mathsf R(j)}=\Tr_j\widehat\rho$.
Under full calibration use the pulled-back realified state itself
as the sole conditional operator.

Let $J$ now denote the nonempty finite set of allowed pivots, equal
to $\{j_*\}$ under full calibration. By Lemma~7 each common sum
admits a mass sequence $N^{(j)}$. Set
\[
 N_k=\max_{j\in J}N^{(j)}_k .
\]
The sequence is nondecreasing and diverges. Each reference projection
increases with prefix length, so all mass bounds hold for this same
$N$. Lemma~7 gives separate completions for each pivot, proving
membership in $\mathcal M_{\rm UPC}^{\tau}$.

Restricting an all-pivot witness to the specified pivot closes the
inclusions
\[
 \mathcal M_{\rm UPC}^{\tau,j}\subseteq\mathcal Q_{\rm cal}^\tau
 \subseteq\mathcal M_{\rm UPC}^{\tau}\subseteq\mathcal M_{\rm UPC}^{\tau,j}.
\]
The intermediate physical realization permits a fresh choice of free
frameworks and $N$. No compatibility of independently chosen single-pivot
witnesses is assumed. The result concerns exact normal spatial
tensor-product realizations for one fixed trust partition. It makes
no assertion of a common realization across different partitions,
of closure, or of equivalence to general commuting-operator models
or networks with independent sources.

\section{Mass bounds and reductions}\label{sec:limits}

\subsection{Corollary 1. Complete readouts in finite dimension}

Fix the data of Theorem~1 with $2\le D_{\RR}<\infty$. Keep (D),
UPC-1, and UPC-4. Replace UPC-3 by the complete finite readout equalities
\begin{equation}
 \sum_{\biidx\in\prod_{\ell\in\RR}J_\ell}
 \Wread\,z_{e,r_{\by,\biidx}}=\Pjoint
 \qquad(e=(a\mid x),\by,\bbout).
 \tag{E}\label{eq:full}
\end{equation}
These three families on (D) are equivalent to $\exists N\in\mathcal N$
such that $\UPCmin(P;\Theta,N,j)$ holds. For a prescribed $N$ one
must also impose, on the same coordinates,
\begin{equation}
 \sum_a\sum_{i=1}^{N_k} z_{a\mid x^0,[Vu_i^*]}\ge 1-2^{-k}
 \qquad(k\ge1,\ N_k<D_{\RR}).
 \tag{M}\label{eq:early}
\end{equation}
All rows have finite support, so Lemma~1 applies to these modified
systems as well. Only finitely many rows occur in~\eqref{eq:early}.
The rotations still range over a continuum.

Indeed, take a common completion and sum~\eqref{eq:full} over
$\bbout$ for any one $\by$. Stochasticity gives the sum $q_e$ on that
readout basis. The embedded basis and $(Vu_i^*)_i$ are bases of the
same subspace $V\Krec$. Finite plane rotations and sign changes inside
this subspace carry one to the other, preserving the sum by UPC-1.
This argument excludes the extra normal direction when $D_{\RR}=2$.
Summing over $a$ at $x^0$ gives total reference mass one. This proves
UPC-2 whenever $N_k\ge D_{\RR}$. Equation~\eqref{eq:early} covers the
remaining indices if $N$ is prescribed. Otherwise $N_k=\max\{D_{\RR},k\}$
suffices. Every prefix of~\eqref{eq:full} respects UPC-3 by nonnegativity.
Conversely, Theorem~1 gives exact readouts and all prescribed mass
bounds. The directional assignment in Lemma~7 then satisfies
\eqref{eq:full} by the finite expansion of Lemma~3 and satisfies
\eqref{eq:early} whenever required.

For example, take a single pivot event, $D_{\RR}=2$, identical ordered
reference and readout bases $(e_1,e_2)$, and deterministic slot labels
$1,2$. For $P=(0,1)$ the form of $\operatorname{diag}(0,1,0)$ in the
three-dimensional catalogue satisfies (D), UPC-1, \eqref{eq:full},
and UPC-4. With $N_k=k$, UPC-3 imposes $z_{e,[Ve_1]}=0$ while UPC-2
requires $z_{e,[Ve_1]}\ge1/2$. A different completion cannot resolve
these demands.

\subsection{Corollary 2. Full calibration}

Let $\UU=\varnothing$ and fix a nonempty physical block with the prescribed
PVM family of Sec.~\ref{sec:cal}. For every nonnegative normalized table
$P(b\mid v)$, a normal physical state on $\mathcal H_{\BB}$ realizing it
exists exactly when UPC-1, UPC-2, and UPC-3 on (D) hold for some
$N\in\mathcal N$ with the prescribed framework. Indeed the formal
pivot makes each UPC-4 row an identity, so the claim follows from
Lemma~1 and Theorem~2. For finite $D_{\RR}$, Corollary~1 reduces these
requirements to UPC-1 and~\eqref{eq:full} on (D). For prescribed $N$,
Theorem~1 requires the auxiliary real state itself to meet its reference
bounds. In finite dimension the additional rows are precisely
\eqref{eq:early}. In infinite dimension all of UPC-2 is retained.

For a physical qubit measured in its computational basis, order the
four real slots $f_1,\ldots,f_4$ in both bases by outcome, two slots
per outcome. The second physical basis state gives $(0,1)$. The auxiliary
form of $\proj{f_3}$ realizes the complete readout, yet $N_k=k$ forces
the inconsistent first-slot bounds in the preceding example.
Also, if one keeps only upper bounds on the readouts and discards
UPC-2, the zero completion works for every table. For instance, the
two binary questions about two orthogonal rank-one projections cannot
both have affirmative probability one, since their sum is bounded by
the identity.

\subsection{Why the sequence must precede the finite tests}

On $\ell^2(\mathbb N_{>0},\mathbb C)$ fix all binary tests of individual
basis projections. Give each affirmative outcome probability zero.
Consider an arbitrary finite selection of rotation, common-sum and
readout rows and finitely many requested mass levels. Only finitely
many physical input labels are tested by readout rows. Choose a basis
state outside that list. Its realification and Lemma~7 give a directional
assignment with the required readouts on the list. All rotation and
common-sum rows hold, and the sequence can now be chosen to meet every
mass level. The pivot has probability one throughout. Were one sequence
to work for every finite family, Lemma~1 and Theorem~2 would give a
normal state with zero diagonal in a complete basis. This contradicts
unit trace.

There is also no requirement of one sequence for all tables. Order the
auxiliary slots in pairs by physical index in the preceding example.
For any proposed $N_1$, choose a physical basis state with both slots
after $N_1$. Certainty for its own projection forces every matching
positive unit-trace auxiliary operator to be supported on that pair.
Indeed, the squared Hilbert--Schmidt norm of its square root projected
onto the complement is zero. Its first reference mass is zero, below
$1/2$. The quantifiers therefore allow the sequence to depend on the
table while keeping it fixed across the finite tests of that table.

\section{Physical tomography and the limits of decoding}\label{sec:tomography}

\subsection{Lemma 8. Identification by calibrated product tests}

Theorem~2 requires no tomography. To decide when its readouts identify
an operator, consider the physical map
$\Phi_{\mathcal T}(X)=(\Tr(XT_{b\mid v}))_{b,v}$ on self-adjoint
trace-class operators. Tomographic completeness means injectivity
on this real vector space~\cite{DAriano}. In a finite or countably
infinite orthonormal basis $(e_k)$ take binary PVMs given by the rank-one
projections along
\begin{equation}
 e_k,\qquad (e_k+e_l)/\sqrt2,\qquad (e_k+i e_l)/\sqrt2
 \quad(k<l\ \text{for the pairs})
\end{equation}
and their complements. Only the rank-one members need have finite
support. There are $h^2$ directions in dimension $h$, with $(I,0)$
permitted for $h=1$, and countably many in infinite dimension.

Call these projections $Q_k,Q^+_{kl},Q^i_{kl}$ locally in this proof.
Writing $\ket{k}=e_k$, we have
\begin{align}
 A_{kl}&=2Q^+_{kl}-Q_k-Q_l=\ket{k}\bra{l}+\ket{l}\bra{k},\\
 B_{kl}&=2Q^i_{kl}-Q_k-Q_l=-i\ket{k}\bra{l}+i\ket{l}\bra{k}.
\end{align}
For $X_{kl}=\bra{k}X\ket{l}$, self-adjointness gives
\begin{equation}
 X_{kk}=\Tr(XQ_k),\qquad
 \operatorname{Re}X_{kl}=\tfrac12\Tr(XA_{kl}),\qquad
 \operatorname{Im}X_{kl}=-\tfrac12\Tr(XB_{kl}).
\end{equation}
The sign in the last identity follows from using $+i e_l$. Since
$\ket{k}\bra{l}=(A_{kl}+i B_{kl})/2$, the complex span contains all
matrix units. For finitely many physical factors, the products of local
matrix units belong to the span of products of the local test projections.
All matrix elements are therefore determined by the product readouts.
Finite-support vectors are dense, and trace-class operators are bounded,
so these matrix elements determine $X$. The same reasoning applies to
each conditional operator separately. The imaginary superpositions
are essential to this argument on complex operators. UPC-4 instead
compares real symmetric compressions.

In infinite dimension, coordinatewise convergence is weaker than
trace-norm convergence on the entire self-adjoint trace class. For the
single-space tests above, $X_n=\proj{n}-\proj{n+1}$ has trace norm
two while every fixed readout, including that of the complement,
eventually vanishes. There is a useful qualification for states.
Suppose state readouts converge to those of a \emph{normal state} $\rho$.
Let $P_m$ project onto the first $m$ basis vectors. For any state
$\sigma$, write
$\sigma-P_m\sigma P_m=(I-P_m)\sigma+P_m\sigma(I-P_m)$.
Splitting each $\sigma$ into two square roots and using the
Hilbert--Schmidt product inequality gives
\begin{equation}
 \|\sigma-P_m\sigma P_m\|_1
 \le 2\sqrt{\Tr[(I-P_m)\sigma]} .
\end{equation}
Choose $m$ so that the right side for $\rho$ is small. Convergence of
the first $m$ diagonal entries gives the same tail control eventually
for the approximating states. The finite compressions converge in trace
norm by the matrix-element formulas, so the triangle inequality gives
trace-norm convergence. For product tests take products of finite local
projections and apply the same argument. This conclusion requires the
specified normal limit.

\subsection{Why the fixed calibration block has one sign}

Consider two trusted qubits, with
$\rho_\Phi=\proj{\Phi^+}$ and $\ket{\Phi^+}=(\ket{00}+\ket{11})/\sqrt2$.
Suppose the two local tests were realified independently and arbitrary
real states on the two enlarged factors were allowed. After regrouping
factors, the real positive unit-trace state
\begin{equation}
 \widetilde\rho=\tfrac12\rho_\Phi\otimes
 (P_+\otimes P_-+P_-\otimes P_+)
\end{equation}
would be admissible on that auxiliary space. For local self-adjoint
$T_1,T_2$ its predictions are
\begin{align}
 \Tr[\widetilde\rho(\mathcal R_1(T_1)\otimes\mathcal R_2(T_2))]
 &=\tfrac12\Tr[\rho_\Phi(T_1\otimes\overline T_2)]
  +\tfrac12\Tr[\rho_\Phi(\overline T_1\otimes T_2)]\nonumber\\
 &=\Tr[\rho_\Phi^{\mathsf T_2}(T_1\otimes T_2)] .
\end{align}
The two terms are conjugate and real because $\rho_\Phi$ is real
and the trace pairings are of self-adjoint operators. The last equality
uses transpose duality on the second factor. By Lemma~8 all products
of the local binary tests identify the unique physical candidate
\begin{equation}
 \rho_\Phi^{\mathsf T_2}=\frac12
 \begin{pmatrix}1&0&0&0\\0&0&1&0\\0&1&0&0\\0&0&0&1\end{pmatrix},
 \qquad \operatorname{spec}=\{-1/2,1/2,1/2,1/2\}.
\end{equation}
No positive physical operator fits these data. One may add a free
party having just one input and one output. The resulting table is
normalized and no-signaling. For the \emph{modified} readout with
independent signs the single conditional operator is the real restriction
of $\widetilde\rho$. Its real coordinate dimension is 16, so
$N_k=\max\{16,k\}$ and Lemma~7 supply all four tests. The fixed-block
construction of Theorem~2 excludes these opposite signs inside the block,
even for product measurements.

\subsection{Domain of the trace identity and state separability}

For a one-dimensional physical block, the complex state $X=P_-$ has
trace one but $2J_+^*XJ_+=0$. Thus decoding does not preserve trace on
arbitrary complex states. To check the external reality condition,
take an external qubit, the same one-dimensional block and
$X=(P_+\otimes P_++P_-\otimes P_-)/2$. This state is real.
For the Pauli matrix $Y$ on the external qubit,
$\Tr[X(Y\otimes I)]=0$, whereas the decoded operator is $P_+$ and
$\Tr(P_+Y)=1$. Even the positive effect $(I+Y)/2$ gives probabilities
$1/2$ and $1$, respectively.

Finally, the same auxiliary state is the two-rebit example of
Caves, Fuchs, and Rungta~\cite{Caves2001Rebits},
$\eta=(I\otimes I+Y\otimes Y)/4$. Its displayed sign decomposition
is separable over the complex numbers. Any real local density operator
$\alpha$ satisfies $\Tr(\alpha Y)=0$. Real product states and their
trace-norm closed convex hull therefore give zero expectation to the
global real operator $Y\otimes Y$, while $\Tr[\eta(Y\otimes Y)]=1$.
Preserving separability of Hilbert spaces in the sense of a countable
dense set says nothing about preservation of state separability under
this change of scalars. The entanglement question in the Letter refers
to the original complex physical partition.

\section{An exact steering boundary with two biased settings}\label{sec:steering}

\subsection{A common hidden completion for calibrated probabilities}

Alice chooses $i=x,y,z$ and reports $a=\pm1$. Bob measures the fixed
Pauli PVMs $T_{c\mid j}=(I+cS_j)/2$ with $(S_x,S_y,S_z)=(X,Y,Z)$.
Consider the five-parameter family
\begin{equation}\label{eq:st-prob}
 P(a,c\mid i,j)=\tfrac14(1+a b_i+ac\,t_i\delta_{ij}),\qquad
 b_y=0,\qquad |b_i|+|t_i|\le1 .
\end{equation}
For each $i$, the smallest diagonal-setting probability is
$(1-|b_i|-|t_i|)/4$. Thus these bounds are necessary.
The three calibrated readouts determine
$\sigma_{a\mid i}=[(1+a b_i)I+a t_i S_i]/4$ with common sum $I/2$.
Every such table is quantum. Lemma~4 gives the maximally entangled
qubit pair with Alice's effects $2\sigma_{a\mid i}^{\mathsf T}$.
The question is whether the \emph{specified three settings} admit a
local hidden state (LHS) model. This differs from testing a fixed
state under all projective measurements~\cite{NguyenVu2016CriticalRadius}.

A common hidden completion refines Alice's events into eight strategies
$\lambda=(s,t,u)\in\{\pm1\}^3$ with $\lambda_x=s$, $\lambda_y=t$,
$\lambda_z=u$. Use a single pivot input with these eight outcomes in
Sec.~\ref{sec:fixed}. Its as yet unspecified table
$P_{\rm h}(\lambda,c\mid j)$ must sum to Eq.~\eqref{eq:st-prob}
over $\lambda_i=a$. The same marginalization of the completed
direction weights gives one completion of the original table, on
\emph{all} directions. Any stochastic response can be refined this way
by sampling the three answers independently conditional on its hidden
variable and averaging the conditional states within each strategy.
Conversely each strategy specifies a deterministic response. Normalize
the hidden state only for strategies of positive mass.

\textit{Lemma 9.}
Such a completion exists exactly when masses $p_\lambda$ and signed
probability differences $\boldsymbol r_\lambda$ obey
\begin{align}
 p_\lambda&\ge\|\boldsymbol r_\lambda\|,\qquad
 \sum_\lambda p_\lambda=1,\qquad \sum_\lambda\boldsymbol r_\lambda=0,
 \nonumber\\
 \sum_\lambda\lambda_i p_\lambda&=b_i,\qquad
 \sum_\lambda\lambda_i\boldsymbol r_\lambda=t_i\boldsymbol e_i
 \qquad(i=x,y,z).
 \label{eq:st-hidden}
\end{align}
Here $P_{\rm h}(\lambda,c\mid j)=(p_\lambda+c r_{\lambda,j})/2$.

\textit{Proof.}
Theorem~1 and the decoder of Lemma~5 map each hidden outcome to a positive qubit
operator $\tau_\lambda=(p_\lambda I+\boldsymbol r_\lambda\cdot
\boldsymbol S)/2$. Its smaller eigenvalue gives the norm bound.
Matching the marginals gives the remaining equations. Conversely
Eq.~\eqref{eq:st-hidden} gives positive $\tau_\lambda$ summing to
$I/2$. With the identification of Lemma~5, pull back
$\mathcal R(\tau_\lambda)/2$ to the real calibrated coordinates.
Lemma~7 gives all direction weights, and $N_k=\max\{4,k\}$ suffices.
In these coordinates the hidden direction weights are
$z_{\lambda,[v]}=\langle v,K_\lambda v\rangle$, where $K_\lambda$
is the real pullback just constructed. Summing over $\lambda_i=a$
recovers $z_{a\mid i,[v]}$ for one common completion. Only existence
of such a completion is required.
The operators
$G_\lambda=2\tau_\lambda$ form a parent POVM for
$M_{a\mid i}=2\sigma_{a\mid i}$, and any such parent gives the
required hidden operators by division by two. This is the
steering--joint-measurability correspondence~\cite{Uola2015Mapping}
at marginal $I/2$.

\subsection{Eliminating the transverse readout}

Average Eq.~\eqref{eq:st-hidden} with its image under $t\mapsto-t$,
$r_y\mapsto-r_y$. The norm bound and all marginals survive. Hence take
\[
 p_{stu}=p_{su}/2,\qquad
 \boldsymbol r_{stu}=(r_{su,x},t\,w_{su},r_{su,z})/2.
\]
The Boolean Fourier basis $1,s,u,su$~\cite{Grinko2025Compatibility}
solves the remaining planar marginal equations with three free coefficients,
\begin{equation}\label{eq:st-fourier}
 4p_{su}=1+s b_x+u b_z+su c_0,\quad
 4r_{su,x}=s t_x+su k_x,\quad 4r_{su,z}=u t_z+su k_z .
\end{equation}
With $\boldsymbol r_{su}=(r_{su,x},r_{su,z})$, put $f_{su}=\sqrt{p_{su}^2-r_{su,x}^2-r_{su,z}^2}$.
This is the capacity left for its $Y$ readout.

\textit{Lemma 10.}
Restrict $(c_0,k_x,k_z)$ to the four future cones
$p_{su}\ge\sqrt{r_{su,x}^2+r_{su,z}^2}$. An empty domain means
incompatible $X,Z$ settings. Otherwise
\begin{equation}\label{eq:st-cap}
 \mathrm{LHS}\quad\Longleftrightarrow\quad
 |t_y|\le\max_{c_0,k_x,k_z}\sum_{s,u}f_{su}.
\end{equation}
Indeed, projecting any two-setting parent to its $XZ$ plane preserves
the two marginals, and any feasible plane gives such a parent.
The domain is compact since the nonnegative masses sum to one and
bound every readout, hence also their Fourier coefficients. The
continuous sum attains its maximum. Necessity follows from
$|w_{su}|\le f_{su}$ and $\sum w_{su}=t_y$. For sufficiency take
$w_{su}=t_y f_{su}/\sum f_{su}$, all zero for vanishing total capacity.
This recovers every marginal. The capacity is concave on the future
cone since for planar vectors $\boldsymbol r$
\[
 \sqrt{p^2-\|\boldsymbol r\|^2}
 =\inf_{\|\boldsymbol v\|<1}
 (p-\boldsymbol v\cdot\boldsymbol r)/\sqrt{1-\|\boldsymbol v\|^2}.
\]
The infimum follows by choosing $\boldsymbol v$ parallel to
$\boldsymbol r$ and taking its length to $\|\boldsymbol r\|/p$ for $p>0$.
This reduction leaves three variables for the general family.

\subsection{Symmetry and the exact two-setting domain}

Take $b_x=b_z=b$, $t_x=t_z=q$, $\eta=|t_y|$. Output relabeling and
coordinate reflections allow $b,q,\eta\ge0$ with $b+q\le1$, $\eta\le1$.
Put $Q=q/\sqrt2$, $m=(1-b)/2$, $r_D=(r_x+r_z)/\sqrt2$,
$r_A=(r_x-r_z)/\sqrt2$. Exchanging $s,u$ and $r_x,r_z$ and averaging
preserves the table and cannot decrease total capacity. These operations
are symmetries of the cone of hidden probabilities. They need not be
physical channels. With $d=p_{--}$ and $n=r_{--,D}$, solving
Eq.~\eqref{eq:st-fourier} now gives
\begin{equation}\label{eq:st-groups}
\begin{array}{c|ccc}
 (s,u)&p&r_D&r_A\\ \hline
 ++&b+d&Q+n&0\\
 +-&m-d&-Q/2-n&Q/2\\
 -+&m-d&-Q/2-n&-Q/2\\
 --&d&n&0
\end{array}
\end{equation}
Thus the exact threshold for $\eta$ on a nonempty domain is
\begin{equation}\label{eq:st-phi}
 \mathcal T=\max_{d,n}\Phi(d,n),\qquad
 \Phi=\sqrt{(b+d)^2-(Q+n)^2}+\sqrt{d^2-n^2}
      +2\sqrt{(m-d)^2-(Q/2+n)^2-Q^2/4}.
\end{equation}
Each row obeys $p\ge\sqrt{r_D^2+r_A^2}$, in particular $|n|\le d\le m$.

\textit{A family of filtered bounds.}
Use the Minkowski geometry of qubit effects~\cite{BuschSchmidt2010Coexistence}.
For $0\le w<1$ set $h=\sqrt{1-w^2}$, $\gamma=1/h$ and
\[
 p'=\gamma(p+w r_D),\qquad r_D'=\gamma(r_D+w p),\qquad r_A'=r_A .
\]
This preserves $f$ and the future cone. On qubit operators this boost is
congruence by $[\gamma(I+w(X+Z)/\sqrt2)]^{1/2}$, up to the common scalar
needed for a physical invertible filter~\cite{Ku2022Filters}.
Write $j=(s+u)/2$, $k=(s-u)/2$ for each group. Since $j^2+k^2=1$,
$\|(j r_D'+k r_A',f)\|\le p'$. Sum over the four groups, using
$\sum p'=\gamma$, $\sum jp=b$ and $\sum j r_D=\sum k r_A=Q$.
The triangle inequality gives
\begin{equation}\label{eq:st-filter}
 h^2\eta^2+L(w)^2\le h^2\Phi^2+L(w)^2\le1,\qquad
 L(w)=Q(1+h)+bw ,
\end{equation}
where the first inequality applies when the plane supplies $\eta$.
Equivalently, divide the boosted hidden weights and readouts by
$\gamma$ to normalize them. The signed transverse moment becomes
$h t_y$ and the longitudinal combination becomes $L(w)$. Projecting
these two moments onto any unit vector gives a linear bound of one.
Maximizing over the projection gives the stated filter test.

\textit{Corollary 3.}
The $X,Z$ measurements are compatible exactly when
\begin{equation}\label{eq:st-pair}
 b^2+2Q\le1,\qquad
 q\le q_{\rm pair}(b)=\min\{1-b,(1-b^2)/\sqrt2\}.
\end{equation}
This special case of the general pair criterion~\cite{Yu2010Joint}
also provides strictly feasible points for the triple problem.
Indeed, $\sup L=Q+\sqrt{Q^2+b^2}$ gives necessity. At the limiting
$q=q_{\rm pair}(b)$ put $b_c=\sqrt2-1$. For $b\le b_c$ choose
$d=(1-2b-b^2)/4$, $n=-d$ in Eq.~\eqref{eq:st-groups}. The four
masses are $(1+2b-b^2,1+b^2,1+b^2,1-2b-b^2)/4$, all nonnegative,
and $p^2=r_D^2+r_A^2$ row by row. For $b\ge b_c$ take $d=n=0$,
since $Q\le b$ and $m=Q/\sqrt2$. At $q=0$ the independent masses
$(1+sb)(1+ub)/4$ with zero readouts work. For $b<1$ mix the
limiting and independent witnesses with respective weights
$q/q_{\rm pair}$ and $1-q/q_{\rm pair}$. Each cone inequality is
strict for $q<q_{\rm pair}$ because the independent masses are positive.

\subsection{Theorem 3. Global threshold and optimal support}

Throughout the physical domain a common hidden refinement exists if and
only if Eq.~\eqref{eq:st-pair} holds and $\eta\le\mathcal T(b,q)$.
In the interior $b,q>0$, $b+q<1$, $b^2+2Q<1$, let $w_*\in(0,1)$ solve
\begin{equation}\label{eq:st-root}
 \ell=L(w_*)=\frac{w_*}{b+Qw_*},\qquad h_*=\sqrt{1-w_*^2}.
\end{equation}
Write $A=\sqrt{b^2-Q^2}$ wherever real and $B=\sqrt{(1-b)^2-q^2}$.
Then
\begin{equation}\label{eq:st-exact}
 \boxed{\mathcal T(b,q)=
 \begin{cases}
 F=\sqrt{1-\ell^2}/h_*,& w_*\le\ell h_* ,\\
 A+B,&w_*>\ell h_* .
 \end{cases}}
\end{equation}
A symmetric optimal refinement has four positive planar masses for
$w_*<\ell h_*$. The $--$ mass vanishes at equality and throughout the
second branch. This describes the symmetric optimum without assuming
uniqueness of a general parent measurement. On the edges use $1$ for
$q=0$. For $q>0$ use $\sqrt{1-2q^2}$ at $b=0$, zero at $b^2+2Q=1$,
and $A$ at $b+q=1$.

\textit{The optimal filter.}
Write $h(w)=\sqrt{1-w^2}$, $D(w)=w/(b+Qw)-L(w)$ and
$G(w)=[1-L(w)^2]/(1-w^2)$. In the interior
\begin{equation}\label{eq:st-deriv}
 D'(w)=\frac b{(b+Qw)^2}-b+\frac{Qw}{h(w)}>0,\qquad
 G'(w)=\frac{2(b+Qw)D(w)}{(1-w^2)^2}.
\end{equation}
Indeed $b+Qw<1$ and $D(0)=-2Q<0<D(1)=1/(b+Q)-(b+Q)$.
Thus the unique root minimizes $G$ globally. It obeys
$0<w_*<\ell<1$ by Eq.~\eqref{eq:st-root} and $\sup L<1$.
The upper bound $\mathcal T\le F$ is algebraic. Squaring gives
\[
 [w-(Q+bw)(b+Qw)]^2-Q^2(1-w^2)(b+Qw)^2=0 ,
\]
where Eq.~\eqref{eq:st-root} excludes extraneous roots.

\textit{Attainment on the first branch.}
For this construction abbreviate $w=w_*$, $h=h_*$,
$\gamma=1/h$, $D_0=1/\sqrt{1-\ell^2}$ and $E_0=\ell D_0$.
For each row set
\begin{align}
 U_{su}&=\bigl(\gamma(D_0-wE_0j),\gamma(-wD_0+E_0j),E_0 k\bigr),
 & (p,r_D,r_A)_{su}&=f_{su}U_{su},\nonumber\\
 f_{+-}&=f_{-+}=f_m=\frac{Q\sqrt{1-\ell^2}}{2\ell},
 & f_{\pm\pm}&=f_\pm=\frac{F-2f_m\pm wF/\ell}{2}.
 \label{eq:st-wit}
\end{align}
The $U_{su}$ are future unit vectors for the form $p^2-r_D^2-r_A^2$.
Eliminating $b$ in Eq.~\eqref{eq:st-root} gives
\begin{equation}\label{eq:st-params}
 Q=\frac{\ell^2-w^2}{\ell h(1+h)},\qquad
 b=w(1/\ell-Q),\qquad
 \frac{2\ell f_-}{F}=\ell-w-Qh=\frac{(\ell-w)(\ell h-w)}{\ell(1+h)} .
\end{equation}
Hence $f_m,f_+>0$ and $f_-\ge0$ precisely on the stated branch.
To check the marginals put $J=f_+-f_-$. Using
$D_0 F=\gamma$, $E_0 J=w\gamma$ and $2E_0 f_m=Q$ gives
\[
 \sum p=1,\qquad \sum r_D=\sum r_A=0,\qquad
 \sum jp=w(1/\ell-Q)=b,\qquad
 \sum j r_D=\ell-bw-Qh=Q,\qquad \sum k r_A=Q .
\]
The other moments vanish by exchange symmetry. The total capacity is
$F$, so Lemma~10 realizes every $|t_y|\le F$.

\textit{Exhaustion of the possible supports.}
In the interior, a maximizing plane cannot have $p>0$ but $f=0$ in a
row. Mix that plane with weight $\epsilon$ of the strict witness in
Corollary~3. The Lorentz inner product of a nonzero future null vector
with a future interior vector is positive. The new capacity of the row
therefore grows as $c\sqrt{\epsilon}+O(\epsilon^{3/2})$ for $c>0$,
whereas all previously positive capacities change by $O(\epsilon)$
and zero rows cannot decrease. This contradicts maximality. Since
$p_{++}\ge b>0$ and $|r_{\pm\mp,A}|=Q/2>0$, only the $--$ row can vanish.

Suppose all four rows are present. They are then interior, so
$\partial_d\Phi=\partial_n\Phi=0$. For
$U_{su}=(p,r_D,r_A)_{su}/f_{su}$ these equations say that the first two
components of $U_{+-}$ equal those of $(U_{++}+U_{--})/2$.
Write $U_{\pm\pm}=(\cosh(\alpha\pm\delta),\sinh(\alpha\pm\delta),0)$
and put $v=\tanh\alpha$, $\gamma_v=\cosh\alpha$, $D_0=\cosh\delta$,
$E_0=\sinh\delta$. The unit norms and the signs of $r_A$ now fix
\[
 U_{\pm\pm}=(\gamma_v(D_0\pm v E_0),\gamma_v(vD_0\pm E_0),0),
 \qquad U_{\pm\mp}=(\gamma_v D_0,\gamma_v vD_0,\pm|E_0|).
\]
In particular $E_0\ne0$. Apply the boost with velocity $-v$ to the
zeroth and $j$ moments, and use the $k$ moment. With
$C=\sum f_{su}$, $J=f_{++}-f_{--}$, $f_m=f_{+-}=f_{-+}$, this gives
\begin{align*}
 D_0 C&=\gamma_v,&E_0 J&=-v\gamma_v,&2|E_0| f_m&=Q,\\
 D_0 J&=\gamma_v(b-vQ),&E_0(f_{++}+f_{--})&=\gamma_v(Q-vb).
\end{align*}
Eliminating the capacities and writing $\lambda=E_0/D_0$ yields
\[
 b=v(Q-1/\lambda),\qquad
 \lambda=Q(1+\operatorname{sgn}(\lambda)/\gamma_v)-vb .
\]
For $\lambda=-l<0$ the first equation gives $0<v=b/(Q+1/l)<l$,
while the second gives $l=vb-Q(1-1/\gamma_v)<v$. Thus $\lambda>0$
and $v<0$. The two equations force $-v=w_*$ and $\lambda=\ell$ by
uniqueness. The capacities must be Eq.~\eqref{eq:st-wit}, so four
positive rows require $w_*<\ell h_*$.

When $w_*\ge\ell h_*$, a symmetric maximum exists and must have
$d=n=0$. Equation~\eqref{eq:st-groups} fixes the surviving rows,
giving $\mathcal T=A+B$. At equality Eq.~\eqref{eq:st-wit} already has
this support, so the two formulas agree. For $w_*<\ell h_*$, the
four-row witness also rules out a second symmetric optimum at the
origin. Mixing the two would produce distinct interior optima, whereas
the stationary equations fix every row. Thus the optimal symmetric
plane is unique in the interior. Since $D'(w_*)>0$, the root varies
continuously there, and the matching values give continuity across
the transition.

\textit{Edges and intersections.}
At $q=0$ independent biased answers have capacity one, maximal by
normalization, including $(b,q)=(1,0)$. For $b=0$, Eq.~\eqref{eq:st-filter}
at $w=0$ gives $2q^2+\eta^2\le1$. The eight weights $1/8$ with readouts
$(sq,t\,t_y,uq)/8$ attain this condition, as expected for perpendicular
unbiased measurements~\cite{YuOh2013Triple}. If $q>0$ and
$b^2+2Q=1$, the choice $w=b/\sqrt{b^2+Q^2}<1$ gives $L=1$, forcing
$\eta=0$, attained by Corollary~3. Finally if $b+q=1$ and $q>0$,
the $X$ minus outcome has planar readout $-q\boldsymbol e_x/2$ of
norm equal to its mass. Equality in the triangle inequality forces
each contributing nonzero row to point along $-X$ with zero capacity.
The same holds along $-Z$ for the other minus outcome. Their intersection
must vanish, forcing $d=n=0$. Then $B=0$ and the remaining capacity
is $A$. Both $(0,1/\sqrt2)$ and $(\sqrt2-1,2-\sqrt2)$ give zero.
This completes the proof.

\subsection{Two explicit tests for the support transition}

\textit{Corollary 4.}
In the interior, let
\[
 w_0=\frac{\sqrt{1+Q^2-b^2}-bQ}{1+Q^2},\qquad
 h_0=\sqrt{1-w_0^2}.
\]
The first branch, including equality, applies precisely when
$Q\le w_0(1-h_0)/h_0^2$. Indeed $b+Qw_0=h_0$, so
$w_*\le\ell h_*$ is equivalent successively to $b+Qw_*\le h_*$,
$w_*\le w_0$ and $D(w_0)\ge0$. Substitution gives
$D(w_0)=h_0(1+h_0)[w_0(1-h_0)/h_0^2-Q]$. At equality $w_*=\ell h_*$
and $\ell<1$ require $h_*>1/\sqrt2$. Including the limiting endpoints
gives the transition
\begin{equation}\label{eq:st-transition}
 b=h-\frac{(1-h^2)(1-h)}{h^2},\qquad
 q=\sqrt2\,\frac{\sqrt{1-h^2}(1-h)}{h^2},\qquad
 1/\sqrt2\le h\le1 .
\end{equation}
The endpoints are $(\sqrt2-1,2-\sqrt2)$ and $(1,0)$. Conversely,
for every interior $h$ in this interval, $w=\sqrt{1-h^2}$ and
$\ell=w/h$ make the three surviving rows of Eq.~\eqref{eq:st-wit}
strictly positive in the cone. Their minus marginals are strict,
giving $b+q<1$, and the total positive capacity excludes $b^2+2Q=1$.

\textit{Corollary 5.}
For interior parameters with $b>Q$, put
\begin{equation}\label{eq:st-cert}
 g_d=b/A-2(1-b)/B,\qquad g_n=-Q/A-2Q/B .
\end{equation}
The origin $d=n=0$ is optimal exactly when
$g_d+\sqrt{1+g_n^2}\le0$.
Indeed $H=\Phi-\sqrt{d^2-n^2}$ is concave and differentiable at
the origin with gradient $(g_d,g_n)$. Its tangent plane gives
\[
 \Phi(d,n)\le A+B+g_d d+g_n n+\sqrt{d^2-n^2}
 \le A+B+d\bigl(g_d+\sqrt{1+g_n^2}\bigr).
\]
The second inequality is sharp along $n=d g_n/\sqrt{1+g_n^2}$.
Small positive $d$ on this ray is feasible since the other three
rows are strict at the origin. A positive coefficient would therefore
increase $\Phi$ to first order. For $b<Q$ the origin is infeasible,
and for $b=Q>0$ it has a nonzero null row, excluded in Theorem~3.

Equality in the certificate characterizes the transition. In fact
$U_{--}=(-g_d,g_n,0)$ is then future unit and, together with
$f_{--}=0$, completes the two stationary equations for the other
three normalized rows. The moment argument in Theorem~3 still applies,
so $f_-=0$ in Eq.~\eqref{eq:st-params} implies $w_*=\ell h_*$.
Conversely at that transition the four unit vectors of
Eq.~\eqref{eq:st-wit} obey the stationary equations even though one
weight is zero. Their $U_{--}$ therefore gives equality in the certificate.

\subsection{Two steering examples and comparisons}

\begin{figure}[t]
\centering
\begin{tikzpicture}[x=6.65cm,y=4.1cm,font=\sffamily\footnotesize,
  tick/.style={font=\sffamily\scriptsize,inner sep=2pt,text=black!80},
  frame/.style={black!70,line width=.4pt},
  exact/.style={line width=1.05pt,line join=round},
  guide/.style={black!65,densely dashed,line width=.65pt}]
 \edef\bcval{\fpeval{sqrt(2)-1}}
 \gdef\supportpath{}
 \foreach \step in {0,...,80}{
   \edef\hhval{\fpeval{1-(1-1/sqrt(2))*(\step/80)^2}}
   \xdef\supportpath{\supportpath
     (\fpeval{round(1+1/\hhval-1/\hhval^2,6)},
      \fpeval{round(sqrt(2*(1-\hhval^2)),6)})}
 }
 \fill[inkblue!8] (0,0) rectangle (1,1);
 \fill[black!9] (0,1)--(0,0.707107)--(\bcval,1)--cycle;
 \fill[oxide!17] plot coordinates {\supportpath} --(1,1)--cycle;
 \draw[guide] (0,0.707107)--(\bcval,1);
 \draw[exact,inkblue] plot coordinates {\supportpath};
 \draw[frame] (0,0) rectangle (1,1);
 \foreach \pos in {0,0.2,0.4,0.6,0.8,1}{
   \draw[frame] (\pos,0)--++(0,-.013) node[tick,below] {\pos};
   \draw[frame] (0,\pos)--++(-.008,0) node[tick,left] {\pos};
 }
 \node[anchor=south west,inner sep=0pt] at (0,1.05) {\textbf{(a)}\enspace Optimal support};
 \node at (.5,-.136) {$b$};
 \node[rotate=90] at (-.124,.5) {$q/(1-b)$};
 \node[tick] at (.146,.944) {No $X,Z$ parent};
 \node[align=center,inkblue] at (.36,.43) {Four groups\\$p_{--}>0$};
 \node[align=center,oxide,font=\sffamily\scriptsize] at (.878,.845) {Three groups\\$p_{--}=0$};
 \filldraw[fill=black,draw=white,line width=.55pt] (.6,.975) circle (2.3pt);
 \begin{scope}[xshift=8.22cm]
   \edef\hcrit{\fpeval{2/(1+sqrt(2.6))}}
   \edef\wcrit{\fpeval{sqrt(1-\hcrit^2)}}
   \edef\qcrit{\fpeval{sqrt(2)*0.4*\wcrit}}
   \gdef\firstpath{}\gdef\filterpath{}\gdef\secondpath{}
   \foreach \step in {0,...,70}{
     \foreach \part in {1,2}{
       \edef\wwval{\fpeval{(\part=1) ? 0.605893823950650+(\wcrit-0.605893823950650)*\step/70
                             : \wcrit+(0.744329223929995-\wcrit)*\step/70}}
       \edef\hhval{\fpeval{sqrt(1-\wwval^2)}}
       \edef\linval{\fpeval{0.6*(1+\hhval+\wwval^2)}}
       \edef\bigq{\fpeval{1.28*\wwval/(\linval+
                   sqrt(\linval^2+2.56*\wwval^2*(1+\hhval)))}}
       \edef\ffval{\fpeval{sqrt(1-(\wwval/(0.6+\bigq*\wwval))^2)/\hhval}}
       \edef\pointval{(\fpeval{round((sqrt(2)*\bigq-.35)/.05,6)},
                        \fpeval{round((\ffval-.52)/.24,6)})}
       \ifnum\part=1\relax
         \xdef\firstpath{\firstpath\pointval}
       \else
         \xdef\filterpath{\filterpath\pointval}
       \fi
     }
     \edef\qval{\fpeval{0.4-(0.4-\qcrit)*(\step/70)^2}}
     \edef\capval{\fpeval{sqrt(.36-\qval^2/2)+sqrt(max(0,.16-\qval^2))}}
     \xdef\secondpath{\secondpath
       (\fpeval{round((\qval-.35)/.05,6)},\fpeval{round((\capval-.52)/.24,6)})}
   }
   \begin{scope}
     \clip (0,0) rectangle (1,1);
     \foreach \yy in {.55,.60,.65,.70,.75}
        \draw[black!12] (0,{(\yy-.52)/.24})--(1,{(\yy-.52)/.24});
     \fill[oxide!24] plot coordinates {\filterpath} --plot coordinates {\secondpath} --cycle;
     \draw[guide] plot coordinates {\filterpath};
     \draw[exact,inkblue] plot coordinates {\firstpath};
     \draw[exact,oxide] plot coordinates {\secondpath};
     \draw[inkblue,fill=white,line width=.8pt]
       (\fpeval{(\qcrit-.35)/.05},\fpeval{(sqrt(1-(\wcrit/\hcrit)^2)/\hcrit-.52)/.24})
        circle (2pt);
     \draw[black!65,line width=.4pt] (.45,.305)--(.8,.4375);
     \filldraw[fill=black,draw=white,line width=.5pt] (.8,.4375) circle (1.65pt);
   \end{scope}
   \draw[frame] (0,0) rectangle (1,1);
   \foreach \xx in {0.35,0.36,0.37,0.38,0.39,0.40}
      \draw[frame] ({(\xx-.35)/.05},0)--++(0,-.013) node[tick,below] {\xx};
   \foreach \yy in {0.55,0.60,0.65,0.70,0.75}
      \draw[frame] (0,{(\yy-.52)/.24})--++(-.008,0) node[tick,left] {\yy};
   \node[anchor=south west,inner sep=0pt] at (0,1.05) {\textbf{(b)}\enspace Steering threshold at $b=3/5$};
   \node at (.5,-.136) {$q$};
   \node at (-.139,.5) {$\eta$};
   \node[inkblue] at (.13,.717) {Branch I};
   \node[oxide] at (.76,.167) {Branch II};
   \draw[oxide,thin] (.87,.167)--(.979,.188);
   \node[anchor=east,inner sep=1pt] at (.45,.305) {$(0.39,\,5/8)$};
   \node at (.747,.824) {Steerable};
   \node at (.203,.126) {Unsteerable};
   \node[anchor=east,inner sep=1pt] at (.983,.575) {Filter bound $F$};
   \draw[black!65,thin] (.91,.536)--(.944,.348);
 \end{scope}
\end{tikzpicture}
\caption{\label{fig:phase}Optimal hidden support and the filter gap.
(a) For $b<1$, the vertical coordinate is the fraction of the
physical limit $1-b$ attained by $q$. The solid curve separates
the interiors with four and three positive groups in
Eq.~\eqref{eq:st-groups}. The dashed line is the pair limit where
it is restrictive. (b) A section at $b=3/5$ near the physical edge.
The shaded band $\mathcal T<\eta\le F$ passes every test in
Eq.~\eqref{eq:st-filter} despite steering. Dots mark the same triple
in both panels. The curves were drawn directly from
Eqs.~\eqref{eq:st-pair}, \eqref{eq:st-root}, \eqref{eq:st-exact},
and \eqref{eq:st-transition} with AI-assisted TikZ code.}
\end{figure}
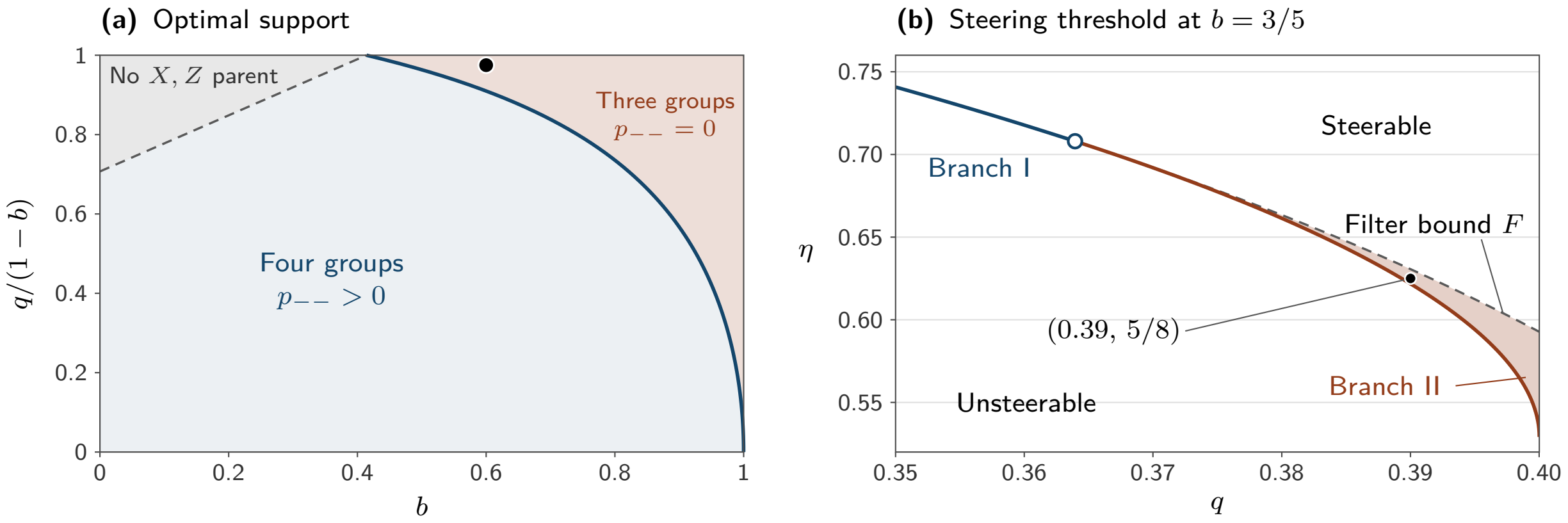

\textit{Pairwise tests.}
The $X,Y$ pair, or equivalently $Z,Y$, is compatible exactly when
\begin{equation}\label{eq:st-R}
 \eta\le R(b,q)=\tfrac12\left[\sqrt{(1+b)^2-q^2}
                      +\sqrt{(1-b)^2-q^2}\right].
\end{equation}
This follows from the pair criterion~\cite{Yu2010Joint}, or directly
by the $Y$ reflection in Lemma~10. The two $X$ groups have masses
$(1+sb)/2$ and $X$ readouts $sq/2$. Their remaining capacities sum to
$R$, and proportional allocation attains the bound.

\textit{A pairwise compatible but jointly incompatible triple.}
Take $(b,q,\eta)=(3/5,39/100,5/8)$, marked in Fig.~\ref{fig:phase}.
We have $b+q=0.99$,
$b^2+2Q<0.912$ and $R>0.820$. Thus every pair is compatible.
Here $0.532<A<0.533$, $0.0888<B<0.089$ and $Q<0.276$ by squaring.
Equation~\eqref{eq:st-cert} gives $g_d<-7.86$, $|g_n|<6.74$,
so Corollary~5 yields
\begin{equation}\label{eq:st-ex2}
 \mathcal T=\sqrt{5679/20000}+\sqrt{79}/100<0.622<5/8 .
\end{equation}
The triple is incompatible and the corresponding assemblage steerable.
This is a three-measurement Specker configuration~\cite{Yadavalli2024Qualitative}
with orthogonal axes and two biased settings. It makes no assertion
about violation of a particular Bell inequality.

At the same point $D(0.7160)<0<D(0.7161)$ by substitution in
$D$ and squaring. Thus $0.7160<w_*<0.7161$ and
$\ell<Q[1+h(0.7160)]+0.7161b<0.898$. Consequently
\begin{equation}\label{eq:st-gap}
 F^2>\frac{1-0.898^2}{0.487344}>\frac{25}{64}.
\end{equation}
Even the globally strongest member of Eq.~\eqref{eq:st-filter}
allows $\eta=5/8$. Equations~\eqref{eq:st-ex2} and~\eqref{eq:st-gap}
separate the exact threshold from this particular family of tests.
Other filter directions and other witnesses are unrestricted.

\textit{A full-rank two-qubit example.}
Take $w_*=7/25$, $h_*=24/25$, $\ell=4/5$. Equations~\eqref{eq:st-wit}
and~\eqref{eq:st-params} give
\[
 b=\frac{55}{224},\qquad q=\frac{585\sqrt2}{1568},\qquad
 \mathcal T=\frac58,\qquad
 (f_{++},f_{+-},f_{-+},f_{--})=\frac{(3537,1755,1755,793)}{12544}.
\]
For any unsteerable table in the symmetric family, project
$(24\eta/25,L(7/25))$ on the unit vector $(3/5,4/5)$ in
Eq.~\eqref{eq:st-filter}. This gives the supporting inequality
\begin{equation}\label{eq:st-witness}
 72\eta+28b+98\sqrt2\,q\le125 ,
\end{equation}
tight at the displayed boundary. Choose $\eta=127/200$. Consider
\[
 \rho=\tfrac14[I\otimes I+b(X+Z)\otimes I
      +q(X\otimes X+Z\otimes Z)-\eta Y\otimes Y] .
\]
A common rotation in the $XZ$ plane aligns $X+Z$ with $Z$ and leaves
the correlation terms invariant. The even and odd parity blocks then
give eigenvalues
\[
 \frac{1+q\pm\sqrt{2b^2+(q+\eta)^2}}4,\qquad
 \frac{1-q\pm\sqrt{2b^2+(q-\eta)^2}}4 .
\]
Both blocks are strictly positive, since
$(1\pm q)^2-2b^2-(q\pm\eta)^2=1-2b^2-\eta^2\pm2q(1-\eta)>0.09$.
Alice's Pauli measurements give Eq.~\eqref{eq:st-prob} with
$t_y=-\eta$, equivalent by outcome relabeling. The excess over
threshold is $1/100$, and the left side of Eq.~\eqref{eq:st-witness}
is $125.72$.

\textit{Three necessary bounds.}
Compare on the same table the inequalities
\begin{equation}\label{eq:st-tests}
 \eta^2+2q^2\le1,\qquad
 \eta^2+q^2\le R(b,q)^2,\qquad
 \eta^2+\frac{2q^2}{1-b^2}\le1\quad(b<1).
\end{equation}
The geometric bound~\cite{Pal2011Approximate,Grinko2025Compatibility}
also follows at $w=0$. For the second, group the hidden rows by $s$.
The vector $(\eta,q)$ is a sum of signed transverse readouts
$(t\,r_{\lambda,y},u\,r_{\lambda,z})$ after fixing $t_y\ge0$.
Its norm is bounded by the sum of their lengths. Within each group
concavity and homogeneity bound this sum by
$\sqrt{(1+sb)^2-q^2}/2$. For the conditional-variance
bound~\cite{Cavalcanti2009Criteria} put
$\boldsymbol V=\boldsymbol r_\lambda/p_\lambda$ on the positive
masses. Then $\|\boldsymbol V\|\le1$ and
$\mathbb E[V_i\mid\lambda_i=a]=a t_i/(1+a b_i)$. Conditional Jensen
gives $\sum_i t_i^2/(1-b_i^2)\le\mathbb E\|\boldsymbol V\|^2\le1$.
For the Specker example the three upper bounds for $\eta$ in
Eq.~\eqref{eq:st-tests} exceed $0.834$, $0.721$ and $0.724$,
respectively. For the full-rank example they exceed $0.665$, $0.645$
and $0.638$. Direct squaring verifies these strict bounds. All three
tests thus allow both steerable examples.

\textit{Coherence and Schur products.}
Consider the direct tests of Propositions 1 and 2 of
Ref.~\cite{Kiukas2022Coherence}. For a diagonal measurement with
effects $D_a$, set $R_D=\sum_a\sqrt{(D_a)_{11}(D_a)_{22}}$.
A necessary condition for the triple is that the remaining pair
have a parent $H$ with $\sum_l|(H_l)_{12}|\le R_D$, in the same
basis. Indeed, for a triple parent $G_{al}$ one can take
$H_l=\sum_a G_{al}$. Positivity bounds $|(G_{al})_{12}|$ by the
geometric mean of its diagonal entries, and Cauchy--Schwarz in $l$
gives the required bound. A sufficient construction takes a parent of the pair after
dividing each off-diagonal entry of its marginals by $R_D>0$.
Indeed the Schur products of that parent with the matrices
$[\sqrt{(D_a)_{ii}(D_a)_{jj}}]_{ij}$ give a triple parent.

With $X$ diagonal, $R_D=R(b,q)$. Choose the $Y,Z$ parent
\[
 H_{tu}=\tfrac14[(1+ub)I+u qZ+t w_uY],\qquad
 \sum_{t,u}|(H_{tu})_{12}|=
 \tfrac12\bigl(\sqrt{q^2+w_+^2}+\sqrt{q^2+w_-^2}\bigr).
\]
For the Specker and full-rank examples use $(w_+,w_-)=(1.17,0.08)$
and $(0.74,0.53)$, respectively. In both cases $w_++w_-=2\eta$
and $q^2+w_u^2<(1+ub)^2$, so the marginals and positivity hold.
The two coherences are below $0.816$ and $0.829$, respectively,
whereas $R>0.820$ and $R>0.833$. Symmetry covers diagonal $Z$.
For diagonal $Y$ take the optimal planar parent
$p_{su}I+r_{su,x}X+r_{su,z}Z$ from each boundary. Its coherence is
$\sum_{s,u}\sqrt{r_{su,D}^2+r_{su,A}^2}$. This equals $q+Q<0.666$
for the Specker example and is below $0.771$ by Eq.~\eqref{eq:st-wit}
for the full-rank example. In each case it lies below
$R_D=\sqrt{1-\eta^2}$, respectively greater than $0.780$ and $0.772$.
Thus every chosen diagonal axis admits a candidate passing this
necessary test.

Now test sufficiency at $\eta=\mathcal T$. For the Specker parameters
both $q/R>0.475$ and $q/\sqrt{1-\mathcal T^2}>0.497$ exceed $1-b=0.4$.
All three inverse scalings already violate positivity of a marginal.
For the full-rank example and diagonal $X$ or $Z$, Eq.~\eqref{eq:st-R}
for the rescaled pair requires
$\eta\le R(b,q)R(b,q/R(b,q))<0.619<5/8$.
For diagonal $Y$ the rescaled pair violates Eq.~\eqref{eq:st-pair}
since $b^2+2Q/\sqrt{1-\mathcal T^2}>1.016$. These gaps concern
direct application on the three axes. They leave open other
decompositions and combinations of tests.

For $b<1$, the rescaling used in the channel construction of
Ref.~\cite{Chitambar2026Destroying} (Theorem~3) suggests a direct
sufficient test here. Replace both biased lengths by $q/(1-b)$
and apply the unbiased criterion. Indeed, independently replacing the two corresponding
answers by $+1$ with probability $b$ would recover their biases.
This requires $2q^2/(1-b)^2+\eta^2\le1$. For the Specker parameters
the first term alone is $1.90125$ even though $X,Z$ are compatible.
The comparison is specific to this rescaling and does not restrict
the general geometric formulation.

\bibliography{references}